\documentclass[aps,twocolumn,pra,superscriptaddress,amsmath,amssymb]{revtex4-2}
\usepackage{dcolumn}
\usepackage{amsmath}
\usepackage{mathrsfs}
\usepackage{txfonts}
\usepackage{bm}
\usepackage[T1]{fontenc}
\usepackage{xspace}
\usepackage{ulem}
\usepackage{comment}
\usepackage{braket}
\usepackage{lipsum}
\usepackage{bbold}
\usepackage{mathtools}
\usepackage{physics}
\newcommand{\means}[1]{\langle#1\rangle}

\newcommand{\vk}{\bm{k}}
\newcommand{\vq}{\bm{q}}
\newcommand{\vX}{\bm{X}}
\newcommand{\kB}{k_{\mathrm B}}

\usepackage{pifont}

\ifx\pdfoutput\undefined
\usepackage[dvipdfmx]{graphicx}
\usepackage[dvipdfmx]{hyperref}
\usepackage[dvipdfmx]{color}
\usepackage[dvipdfmx]{xcolor}
\else
\usepackage{graphicx}
\usepackage{hyperref}
\usepackage{color}
\usepackage{xcolor}
\usepackage[version=3]{mhchem}
\fi
\hypersetup{
        colorlinks=true,
        citecolor=blue,
        urlcolor=blue,
        linkcolor=blue
}

\begin{document}
\let\emph\textit

\title{
    Antisymmetric thermoelectric effect driven by polarization mode coupling in ferroaxial metals without time-reversal symmetry breaking
}
\author{Aoi Kuwabara}
\author{Joji Nasu}
\affiliation{
  Department of Physics, Graduate School of Science, Tohoku University, Sendai, Miyagi 980-8578, Japan
}

\date{\today}
\begin{abstract}
Thermoelectric transport phenomena in metals involve conversion between heat and charge currents and are strongly influenced by the symmetry of the system.
Thus far, the antisymmetric responses such as the Nernst and Ettingshausen effects have been considered mainly in systems without time-reversal symmetry although they can in principle also arise in systems that preserve this symmetry.
Here, we theoretically propose that the antisymmetric thermoelectric effect appears in metals with ferroaxial order without relying on the time-reversal symmetry breaking.
We introduce a microscopic electron model coupled to a collective excitation from a vortex-like electric polarization alignment.
The Boltzmann transport theory based on the linear response to a temperature gradient is formulated to calculate the antisymmetric part of the thermoelectric response tensor.
We show that skew scattering by the collective mode plays an important role in the low-temperature antisymmetric thermoelectric response when a single band crosses the Fermi level, and that softening the collective mode enhances the antisymmetric thermoelectric response.
Our results provide one possible route to identify the ferroaxial order in metals via the antisymmetric thermoelectric responses and clarify the microscopic origin of the thermoelectric effects in ferroaxial metals.

\end{abstract}
\maketitle


\section{Introduction}
\label{introduction}

Thermal response phenomena have attracted considerable attention for a long time as non-equilibrium phenomena involving multiple degrees of freedom, such as electrons, phonons, and spins.
Among these phenomena, thermoelectric effects are of interest both for fundamental physics and for their applications in energy conversion.
Recently, thermoelectric responses reflecting the topology and electron correlation of materials have been studied intensively~\cite{Xiao2006,Tomczak2018}.
The Nernst and Ettingshausen effects are examples of transverse thermoelectric responses commonly observed in magnetic materials or in an applied magnetic field that breaks time-reversal symmetry~\cite{Miyasato2007,Ikhlas2017,Li2017,Sakai2018}.
These two effects are related by Onsager's reciprocal relation and are not independent of each other~\cite{Onsager1931a,Onsager1931b}.
Such cross-response phenomena are restricted by symmetry, and thus can be used as a probe to investigate the symmetry breaking of materials~\cite{Yatsushiro2021}.

Emergent phenomena based on the symmetry breaking of materials have been widely studied in condensed matter physics.
For example, order that breaks time reversal or spatial inversion gives rise to functionalities such as magnetism and ferroelectricity in materials.
Furthermore, when both of these symmetries are broken, the coupling between electricity and magnetism can give rise to linear magneto-electric effects, as in Cr$_2$O$_3$~\cite{Dzyaloshinskii1960,Astrov1960}.
One of the origins of such cross-coupling phenomena is the emergence of magnetic toroidal order, in which magnetic moments are arranged in a vortex-like manner from a classical viewpoint~\cite{Spaldin2008}.
The electric counterpart of this order, called electric toroidal order, can be described as a vortex-like arrangement of local electric polarizations~\cite{Hayami2018}.
This state preserves time reversal and spatial inversion and breaks mirror symmetries associated with planes containing the principal axis.
Since the order parameter is an axial vector, the electric toroidal order is understood as a type of ferroaxial order~\cite{Hlinka2016,Cheong2018,Cheong2019}.
Thus far, classifications of ferroaxial order based on crystal symmetry and multipoles have been established~\cite{Hlinka2016,Hayami2018Classification,Yatsushiro2021}.
One of the important features of ferroaxial order is that it allows a response perpendicular to the external field with the same symmetry as the input field~\cite{Cheong2021,Hayami2022,Kirikoshi2023}.
In general, in static linear response phenomena, it is not possible to generate an antisymmetric electric polarization (magnetization) perpendicular to an applied electric (magnetic) field because the components of the response tensor are given by second derivatives of the free energy with respect to the electric (magnetic) field.
However, it has been theoretically revealed that, in the presence of ferroaxial order, an electric polarization can be induced in the perpendicular direction by using a temperature gradient since it has the same symmetry as the electric field~\cite{Nasu2022}.
Moreover, ferroaxial systems have been studied in terms of spin-orbit coupling~\cite{Bhowal2024,Inda2025}, longitudinal spin current generation~\cite{Hayami2022,Yamanaka2026_arxiv}, nonlinear magnetostriction~\cite{Kirikoshi2023}, spatially dispersive second-harmonic generation~\cite{Shiro2026}, and spin Hall and Hall responses~\cite{He2026_arxiv,Chatzikyriakou2026_arxiv}.
Other studies have examined ferroaxial moments induced by magnetic structures and orbital-textured charge density waves~\cite{Hayami2022Vortex,Alekseev2024} and higher-rank electric toroidal multipoles~\cite{DiMatteo2017,Hayami2019,Hayami2022,Xie2026}.

Ferroaxial order has been experimentally observed in various materials both in insulating and metallic systems.
In insulating systems, second-harmonic generation~\cite{Jin2020,Zeng2025}, Raman optical activity~\cite{Kusuno2026}, linear electrogyration~\cite{Hayashida2020,Yamagishi2023}, and x-ray diffraction~\cite{Nomura2026} are effective tools for detecting ferroaxial order in candidate materials.
On the other hand, in metallic and semiconducting systems, transport phenomena are also expected to be probes for detecting ferroaxial order in addition to optical measurements.
Off-diagonal elastoresistivity was proposed as a probe of ferroaxial order~\cite{DayRoberts2025}, and its antisymmetric component has been observed in 1T-TiSe$_2$, providing evidence for ferroaxial order in this material~\cite{Edwards2026_arxiv,Jiang2026_arxiv}.
However, the transport response proper to ferroaxial order has not been fully understood, particularly, in terms of its physical picture connected to the vortex-like structure of the electric polarization.

Theoretically, transport properties related to ferroaxial order have been studied in the context of Hall responses in a magnetic field~\cite{Hayami2023} and orbital currents~\cite{Jo2026}.
Meanwhile, ferroaxial order also has the potential to induce transverse responses to a symmetrically equivalent field~\cite{Cheong2021,Hayami2023}.
Based on the previous study of antisymmetric thermopolarization in ferroaxial insulators~\cite{Nasu2022}, we expect antisymmetric thermoelectric responses in ferroaxial metals.
Indeed, Onsager's reciprocal relation allows the existence of antisymmetric thermoelectric responses even without time-reversal symmetry breaking~\cite{Kaganov1979,Hosur2013}, and it has been pointed out that an antisymmetric component of the thermoelectric tensor is allowed in interacting systems without the relevant reflection symmetries~\cite{Schattner2016}.
More recently, composite systems consisting of three isotropic nonmagnetic materials have been proposed to exhibit antisymmetric thermoelectric responses without time-reversal symmetry breaking~\cite{Nam2026_arxiv}.
However, the microscopic mechanism of antisymmetric thermoelectric responses in ferroaxial metals has not been clarified.

The Sommerfeld-Bethe relation~\cite{SommerfeldBethe1933,Jonson1980,Ogata2019}, which reduces to the Mott relation at low temperatures~\cite{Mott1936,MottJones1936}, connects the antisymmetric thermoelectric conductivity with the energy dependence of the Hall conductivity~\cite{Xiao2006,Konye2025}.
By Onsager's reciprocal relation, the Hall conductivity vanishes in a time-reversal-symmetric system~\cite{Onsager1931a,Onsager1931b}.
One possible source of deviations from the Sommerfeld-Bethe relation is the coupling between electrons and collective excitations such as phonons~\cite{Jonson1990,Ogata2019}.
Phonon drag has been studied in the context of thermoelectric responses~\cite{Herring1954,Tsaousidou2001} and gives rise to a contribution to the Seebeck coefficient beyond the Sommerfeld-Bethe relation~\cite{Ogata2019,Matsuura2019}.
It has also been proposed that Peltier and Seebeck responses can arise in metal/ferroelectric bilayers from coupling between electrons and ferrons, which are collective excitations of ferroelectric order~\cite{Tang2023}.
The coupling generates a ferron drag effect analogous to phonon drag, and the Peltier response has recently been observed as a current-induced temperature change in Pt/LiNbO$_3$~\cite{Itoh2026_arxiv}.
One can expect that a similar effect can occur in ferroaxial metals, originating from drag effects for the polarization mode from vortex-like arrangements of local polarizations.

In this paper, we investigate the transverse thermoelectric effect in ferroaxial metals to clarify the microscopic origin of this phenomenon.
Since the conventional Boltzmann transport theory for electron systems with elastic scattering cannot describe the antisymmetric thermoelectric responses, we extend the Boltzmann transport theory to include the coupling between electrons and a polarization mode, which is introduced as a collective mode of the local polarizations consisting of a vortex-like electric polarization alignment.
The electron system is described by the three-orbital model on a square-octagon lattice, which is coupled to the polarization mode.
We consider the mode-drag effect, where electrons are driven by the nonequilibrium population of polarization modes under a temperature gradient, in addition to the contribution where the temperature gradient drives the electrons directly, and the electrons are scattered by the polarization modes inelastically.
Performing numerical calculations on the three-orbital model coupled to the polarization mode, we show that the antisymmetric thermoelectric response is nonzero due to the ferroaxial order.
We clarify that skew scattering by the collective mode plays an important role in the low-temperature antisymmetric thermoelectric response when a single band crosses the Fermi level.
We also reveal that the mode-drag and electron-scattering contributions depend differently on the bandwidth of the polarization mode.
Moreover, both contributions to the antisymmetric thermoelectric coefficient are enhanced when the polarization mode is softened, suggesting that it would be worthwhile to measure this response on the ordered side of a ferroaxial transition in real materials.

This paper is organized as follows.
The next section introduces the three-orbital electron model on a square-octagon lattice coupled to a polarization mode with a vortex-like electric polarization alignment as a ferroaxial order.
In Sec.~\ref{sec:method}, we formulate the Boltzmann theory for the transverse thermoelectric effect by considering the expansion with respect to the electron-mode coupling.
Using this formulation, we examine the origin of the antisymmetric thermoelectric response by classifying contributions from different scattering mechanisms in Sec.~\ref{sec:asymmetric_scattering}.
In particular, we clarify the role of skew scattering in the antisymmetric thermoelectric response.
In Sec.~\ref{sec:result}, we present the numerical results of the antisymmetric thermoelectric response.
The symmetry argument for the antisymmetric thermoelectric response and implications for real materials are given in Sec.~\ref{sec:discussion}.
Finally, Sec.~\ref{sec:summary} is devoted to the summary.

\section{Model}
\label{sec:model}

\begin{figure*}[t]
\begin{center}
\includegraphics[width=2\columnwidth,clip]{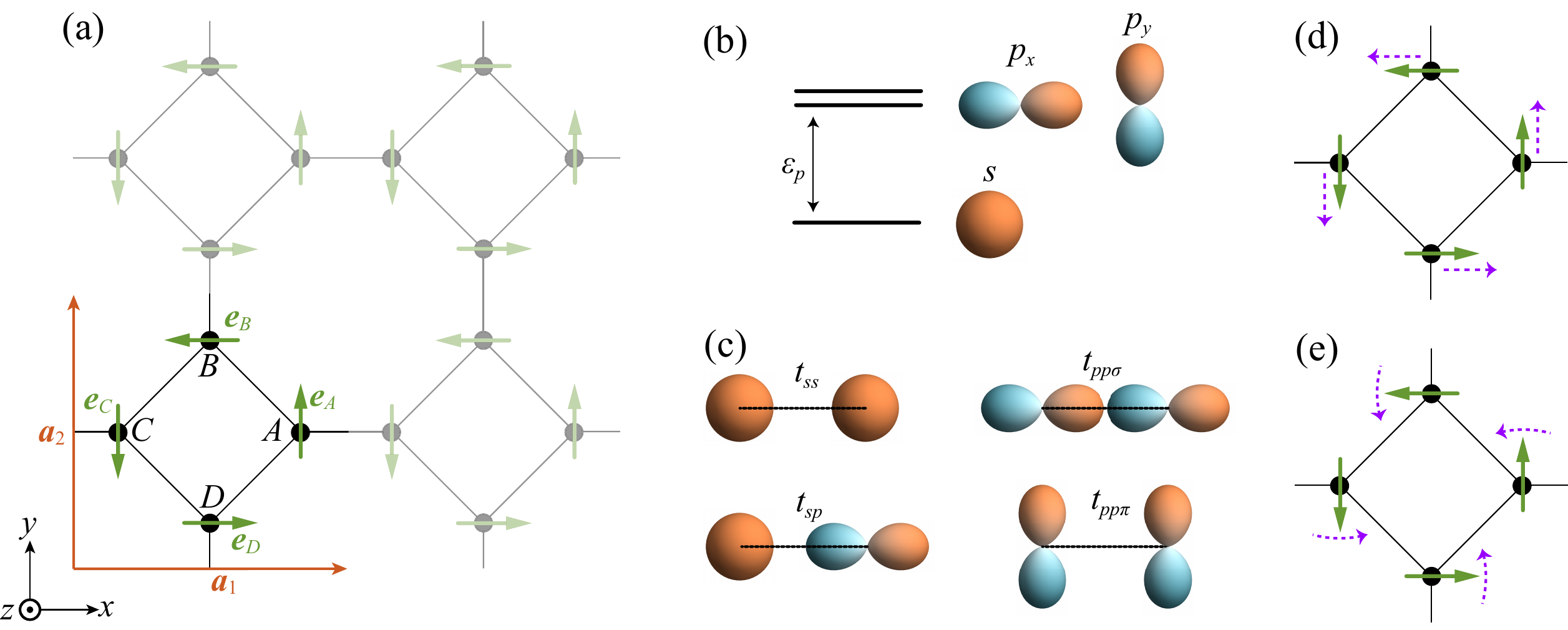}
\caption{
(a) Square-octagon lattice with the four sublattices $A$, $B$, $C$, and $D$ on the $x$-$y$ plane. The translational vectors $\bm{a}_1$ and $\bm{a}_2$ are shown by the brown arrows.
At each sublattice $X$, the unit vector $\bm{e}_X$ points in the direction of the ferroaxial component of the local polarization for $G>0$.
(b) Schematic pictures of $s$, $p_x$, and $p_y$ orbitals and their local energy level.
(c) Slater-Koster parameters for the hopping integrals between the nearest-neighbor sites.
(d),(e) Schematic pictures of (d) the amplitude mode and (e) the rotational mode of the polarizations.
}
\label{fig:lattice}
\end{center}
\end{figure*}

\begin{figure}[t]
\begin{center}
\includegraphics[width=\columnwidth,clip]{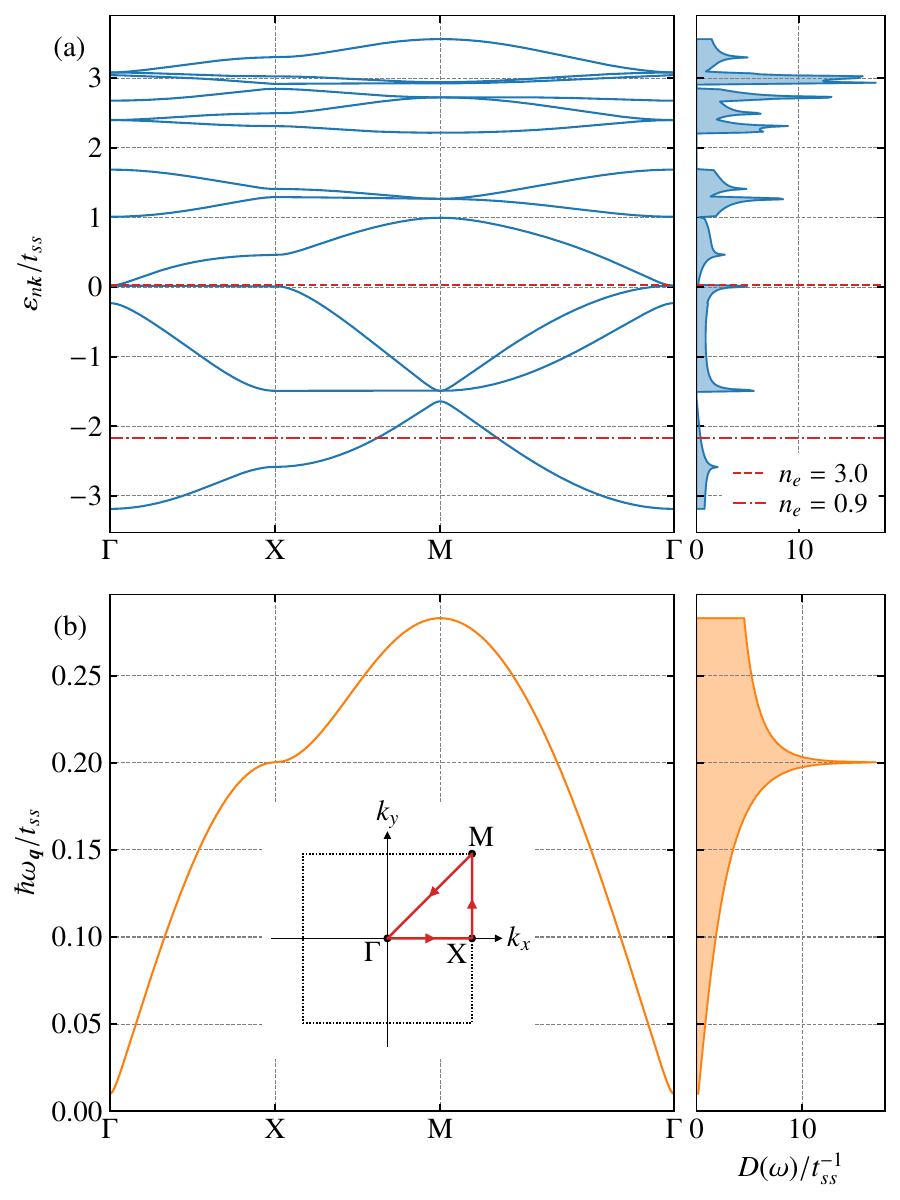}
\caption{
(a) Dispersion relation of electronic bands along the high-symmetry lines in the Brillouin zone and the density of states (DOS) for $\varepsilon_p/t_{ss}=2$, $t_{sp}/t_{ss}=-0.5$, $t_{pp\sigma}/t_{ss}=-0.5$, $t_{pp\pi}=0$, and $G/t_{ss}=1$.
(b) Corresponding plots for the polarization mode with $\hbar\Delta/t_{ss}=0.01$ and $\hbar\Omega/t_{ss}=0.1$.
The dash-dotted and dashed lines in panel (a) indicate the zero-temperature chemical potentials for $n_e=0.9$ and $3$, respectively.
The inset in panel (b) displays the first Brillouin zone of the square-octagon lattice with the high-symmetry points $\Gamma$, $X$, and $M$.
The dispersions in panels (a) and (b) are plotted along the path shown in red.
}
\label{fig:band}
\end{center}
\end{figure}

In this study, we consider a model extended from the localized electron system exhibiting an off-diagonal antisymmetric thermopolarization due to a ferroaxial order~\cite{Nasu2022}.
The previous study considered a model with $s$, $p_x$, and $p_y$ orbitals on a square-octagon lattice, in which local polarizations arise from hybridization between the $s$ and $p$ orbitals.
Here, we introduce an itinerant electron model corresponding to the previous localized electron model, which is coupled with a polarization mode.
The three-orbital itinerant electron model on a square-octagon lattice [Fig.~\ref{fig:lattice}(a)] is described by the following Hamiltonian:
\begin{align}
  \mathcal{H}_{\mathrm{el}}&=-\sum_{\means{ij}}\sum_{\alpha,\beta}t_{ij}^{\alpha\beta}c^\dagger_{i\alpha}c_{j\beta}+\mathrm{H.c.}\notag\\
  &\quad+\varepsilon_p\sum_i\left(c^\dagger_{ip_x}c_{ip_x}+c^\dagger_{ip_y}c_{ip_y}\right)
  -G\sum_i \bm{P}_i\cdot \bm{e}_i,
\end{align}
where $c_{i\alpha}$ is the annihilation operator of an electron at site $i$ with orbital $\alpha=s,p_x,p_y$, $t_{ij}^{\alpha\beta}$ is the hopping integral from orbital $\beta$ at site $j$ to orbital $\alpha$ at site $i$ between the nearest-neighbor sites $\means{ij}$, and $\varepsilon_p$ is the on-site energy of the $p$ orbitals, as shown in Fig.~\ref{fig:lattice}(b).
We omit the spin degree of freedom for simplicity because electronic spin is not relevant to the phenomena addressed in this study.
We assume that the length of the translational vectors of the square-octagon lattice is unity and the lengths of all nearest-neighbor bonds are equal to each other.
The matrix elements of the hopping integrals are given by the Slater-Koster parameters $t_{ss}$, $t_{sp}$, $t_{pp\sigma}$, and $t_{pp\pi}$~\cite{Slater1954}, as shown in Fig.~\ref{fig:lattice}(c).
The last term represents the ferroaxial ordering with the magnitude $G$, where $\bm{P}_i=(P_i^x,P_i^y)$ is the local polarization operator at site $i$ defined by $P_i^\mu=c_{is}^\dagger c_{ip_\mu}+c_{ip_\mu}^\dagger c_{is}$ and $\bm{e}_i$ is the unit vector whose direction depends on the sublattice: $\bm{e}_i=(0,1)$, $(-1,0)$, $(0,-1)$, and $(1,0)$ for the $A$, $B$, $C$, and $D$ sublattices, respectively, as shown in Fig.~\ref{fig:lattice}(a).
This ferroaxial ordering breaks reflection symmetry in all four vertical mirror planes and twofold rotation symmetry about all four in-plane axes. It preserves reflection in the $xy$ plane and fourfold rotation about the $z$ axis.

The electronic Hamiltonian $\mathcal{H}_{\mathrm{el}}$ is rewritten in the momentum space by introducing the Fourier transformation of the electron operator as $c_{lX\alpha}=\frac{1}{\sqrt{N_c}}\sum_{\vk}e^{i\vk\cdot \bm{R}_l}c_{\vk X\alpha}$, where the site index $i$ is identified by the unit cell index $l$ and sublattice index $X$, $N_c$ is the number of unit cells, and $\bm{R}_l$ is a representative position vector of unit cell $l$.
In this representation, the Hamiltonian is described as $\mathcal{H}_{\mathrm{el}}=\sum_{\vk}\bm c^\dagger_{\vk}h(\vk)\bm c_{\vk}$ using the 12-component vector $\bm c_{\vk}$ with respect to sublattice $X$ and orbital $\alpha$, where $h(\vk)$ is a $12\times 12$ matrix.
Finally, we diagonalize $h(\vk)$ as $\mathcal{H}_{\mathrm{el}}=\sum_{n,\vk}\varepsilon_{n\vk}d^\dagger_{n\vk}d_{n\vk}$, where $d_{n\vk}$ is the annihilation operator of an electron in the $n$-th band with momentum $\vk$ and $\varepsilon_{n\vk}$ is the corresponding energy and its eigenvector is represented as $\bm{w}_{n\vk}$.
The dispersion relation $\varepsilon_{n\vk}$ and the density of states (DOS) are shown in Fig.~\ref{fig:band}(a).

Motivated by the collective excitations of local electric polarizations studied in Ref.~\cite{Nasu2022}, we next consider a bosonic mode coupled to the electronic polarizations.
For simplicity, we consider a single normal mode in the unit cell, whose coordinate $Q_l$ is measured from its equilibrium position, and the Hamiltonian of the polarization mode is given by 
\begin{align}
  \mathcal{H}_{\mathrm{pol}}=\sum_{l}\frac{1}{2}\left(\Pi_l^2+\Delta^2Q_l^2\right)+\frac{\Omega^2}{2}\sum_{\means{l,l'}}\left(Q_l-Q_{l'}\right)^2,
\end{align}
where $\Pi_l$ is the conjugate momentum of the normal mode $Q_l$ in the unit cell $l$, and $\Delta$ and $\Omega$ are the parameters representing the excitation gap and the interaction between nearest-neighbor unit cells $\means{l,l'}$, respectively.
At $\Delta=0$, the collective mode becomes gapless and is regarded as an acoustic mode.
Since polarization modes are usually gapped in real materials, we focus on the case with $\Delta>0$ in this study.
A small gap $\Delta$ can result from the softening of the normal mode near a phase transition.
In the insulating model, low-energy modes enhance antisymmetric thermopolarization near a phase boundary in the ferroaxial phase~\cite{Nasu2022}.
We therefore expect a stronger transverse thermoelectric response for a smaller mode gap also in the present metallic model.
The quantities $Q_l$ and $\Pi_l$ can be expressed in terms of bosonic operators $b_{\vq}$ and $b^\dagger_{\vq}$ in the momentum space as
$Q_l=\frac{1}{\sqrt{N_c}}\sum_{\vq}\sqrt{\frac{\hbar}{2\omega_{\vq}}}e^{i\vq\cdot\bm R_l}\left(b_{\vq}+b^\dagger_{-\vq}\right)$ and $\Pi_l=\frac{1}{i\sqrt{N_c}}\sum_{\vq}\sqrt{\frac{\hbar\omega_{\vq}}{2}}e^{i\vq\cdot\bm R_l}\left(b_{\vq}-b_{-\vq}^\dagger\right)$, where $\omega_{\vq}=\sqrt{\Delta^2+2\Omega^2(2-\cos q_x-\cos q_y)}$ is the dispersion relation of the resulting bosonic mode.
Using these bosonic operators, the Hamiltonian is rewritten as $\mathcal{H}_{\mathrm{pol}}=\sum_{\vq}\hbar\omega_{\vq}\left(b^\dagger_{\vq}b_{\vq}+\frac12\right)$.
The dispersion relation of the bosonic mode and its DOS are shown in Fig.~\ref{fig:band}(b).

Finally, we introduce the coupling between electrons and the bosonic mode.
We assume that the amplitude mode couples to the longitudinal component of the local polarization operator $\bm{P}_i$ along $\bm{e}_i$ in the unit cell $l$ [Fig.~\ref{fig:lattice}(d)] as
\begin{align}
  \mathcal{H}_{\mathrm{ep}}=g\sum_{l}Q_{l}\sum_{i\in l} \left(\bm{P}_i-\means{\bm{P}_i}_{\mathrm{eq}}\right)\cdot \bm{e}_i,
\end{align}
where $g$ is the coupling constant, and $\means{\bm{P}_i}_{\mathrm{eq}}$ is the equilibrium value of the electronic polarization operator.
This Hamiltonian is rewritten in the momentum space as~\cite{Giustino2017}
\begin{align}
  \mathcal{H}_{\mathrm{ep}}=\frac{1}{\sqrt{N_c}}\sum_{\vk\vq,mn}\mathcal M_{mn}(\vk,\vq)\,d^\dagger_{m,\vk+\vq}d_{n\vk}\left(b_{\vq}+b^\dagger_{-\vq}\right).
\end{align}
In this expression, we omit the term linear in $Q_l$ proportional to $\means{\bm{P}_i}_{\mathrm{eq}}$ because it does not contribute to electronic transitions.
Here, the vertex $\mathcal M_{mn}(\vk,\vq)$ is given by
\begin{equation}
 \mathcal M_{mn}(\vk,\vq)=g\sqrt{\frac{\hbar}{2\omega_{\vq}}}\bm{w}_{m,\vk+\vq}^\dagger O_{\mathrm{amp}} \bm{w}_{n\vk},
 \label{eq:vertex}
\end{equation}
where $O_{\mathrm{amp}}$ is a $12\times 12$ matrix such that $\sum_{i\in l} \bm{P}_i\cdot \bm{e}_i = \bm{c}_l^\dagger O_{\mathrm{amp}} \bm{c}_l$ with $\bm{c}_l$ being the 12-component vector of the electron operators for sublattice $X$ and orbital $\alpha$ in the unit cell $l$.

Then, the total Hamiltonian of the system is given by
\begin{align}
 \mathcal{H}&=\sum_{\vk,n}\varepsilon_{n\vk}\,d^\dagger_{n\vk}d_{n\vk}
 +\sum_{\vq}\hbar\omega_{\vq}\left(b^\dagger_{\vq}b_{\vq}+\frac12\right)\notag\\
 &\quad+\frac{1}{\sqrt{N_c}}\sum_{\vk,\vq,n,m}\mathcal M_{mn}(\vk,\vq)d^\dagger_{m,\vk+\vq}d_{n\vk}\left(b_{\vq}+b^\dagger_{-\vq}\right).
 \label{eq:H_total}
\end{align}
We also consider a rotational mode that couples to the transverse component of the local polarization. This coupling is treated by replacing the matrix $O_{\mathrm{amp}}$ with the matrix $O_{\mathrm{rot}}$ introduced such that $\sum_{i\in l} \bm{P}_i\cdot (\hat{\bm z}\times\bm{e}_i) = \bm{c}_l^\dagger O_{\mathrm{rot}} \bm{c}_l$, where $\hat{\bm z}$ is the unit vector along the $z$ axis.
The rotational mode is shown schematically in Fig.~\ref{fig:lattice}(e).

\section{Boltzmann theory for transverse thermoelectric effect}
\label{sec:method}

In this section, we introduce the method for analyzing the transverse thermoelectric effect in ferroaxial metals based on the Boltzmann equations.
We adapt the Boltzmann formulation with electron-phonon couplings introduced in Refs.~\cite{Protik2020,ProtikBroido2020,Protik2022} to the present system and calculate the transverse thermoelectric conductivity.
The steady Boltzmann equations for electrons and a bosonic mode under an external electric field $\bm{E}$ and temperature gradient $\bm{X}=-\bm\nabla_{\bm{r}} T$ are given by
\begin{align}
\bm v_{n\vk}\cdot\bm\nabla_{\bm r}f_{n\vk}^{\mathrm{tot}}-\frac{e\bm{E}}{\hbar}\cdot\bm\nabla_{\vk}f_{n\vk}^{\mathrm{tot}}
 &=-\frac{\delta f_{n\vk}}{\tau_e}+I_{e,n\vk},
 \label{eq:be_e}\\
 \bm u_{\vq}\cdot\bm\nabla_{\bm r}n^{\mathrm{tot}}_{\vq}
 &=-\frac{\delta n_{\vq}}{\tau_p}+I_{p,\vq}.
 \label{eq:be_p}
\end{align}
Here, $\bm{v}_{n\vk}=\frac{1}{\hbar}\bm\nabla_{\vk}\varepsilon_{n\vk}$ and $\bm{u}_{\vq}=\bm\nabla_{\vq}\omega_{\vq}$ are the group velocities of electrons and a bosonic mode, respectively.
In addition, $f^{\mathrm{tot}}_{n\vk}= f_{n\vk}^0+\delta f_{n\vk}$ and $n^{\mathrm{tot}}_{\vq}= n_{\vq}^0+\delta n_{\vq}$ are the nonequilibrium distribution functions of the electrons and the bosonic mode, where $f_{n\vk}^0=(e^{\xi_{n\vk}/\kB T(\bm{r})}+1)^{-1}$ with $\xi_{n\vk}=\varepsilon_{n\vk}-\mu$ and $n_{\vq}^0=(e^{\hbar\omega_{\vq}/\kB T(\bm{r})}-1)^{-1}$ are the local equilibrium distribution functions for fermions and bosons under the local temperature $T(\bm{r})=T-\bm{r}\cdot \bm{X}$, respectively, and $\delta f_{n\vk}$ and $\delta n_{\vq}$ are deviations from the local equilibrium parts.
In the right-hand side of Eqs.~\eqref{eq:be_e} and \eqref{eq:be_p}, the second terms $I_{e,n\vk}$ and $I_{p,\vq}$ are the collision integrals due to the scattering between electrons and a bosonic mode, and other contributions are approximated by the relaxation time approximation with the relaxation times $\tau_e$ and $\tau_p$ for electrons and a bosonic mode, respectively.
We assume that the chemical potential $\mu$ is uniform in space since the gradient of the chemical potential can be absorbed by introducing an electrochemical field $\bm{\mathcal E}= \bm{E}+\bm\nabla_{\bm r}\mu/e$~\cite{Ashcroft1976_13}.
We also assume that the relaxation times $\tau_e$ and $\tau_p$ are constants for simplicity.
Up to the first order of the external fields $\bm{E}$ and $\bm{X}$ in the left-hand side of Eqs.~\eqref{eq:be_e} and \eqref{eq:be_p}, the Boltzmann equations are rewritten as
\begin{align}
  f_{n\vk}(1-f_{n\vk})\frac{\xi_{n\vk}\,\bm v_{n\vk}\cdot\vX}{\kB T^2}-f_{n\vk}(1-f_{n\vk})\frac{e\bm v_{n\vk}\cdot\bm E}{\kB T}=\frac{\delta f_{n\vk}}{\tau_e}- I_{e,n\vk},\label{eq:be_e2}
\end{align}
and 
\begin{align}
  n_{\vq}(1+n_{\vq})\frac{\hbar\omega_{\vq}\,\bm u_{\vq}\cdot\vX}{\kB T^2}=\frac{\delta n_{\vq}}{\tau_p}- I_{p,\vq},\label{eq:be_p2}
\end{align}
where $f_{n\vk}=(e^{\xi_{n\vk}/\kB T}+1)^{-1}$ and $n_{\vq}=(e^{\hbar\omega_{\vq}/\kB T}-1)^{-1}$ are the equilibrium distribution functions for electrons and a bosonic mode, respectively.
Note that, as shown in Ref.~\cite{Schattner2016} for noninteracting electrons, elastic scattering yields $\alpha_{ij}=\alpha_{ji}$ at zero magnetic field.
This implies that the antisymmetric thermoelectric response requires inelastic scattering via the collision processes described by the $I_{e,n\vk}$ and $I_{p,\vq}$ terms due to the electron-mode coupling.

Next, we calculate the collision integrals $I_{e,n\vk}$ and $I_{p,\vq}$ in Eqs.~\eqref{eq:be_e2} and \eqref{eq:be_p2}, respectively, by using Fermi's golden rule via the electron-mode coupling in the last term of Eq.~\eqref{eq:H_total}.
The rates of boson absorption and emission by electrons are given by $\Gamma_{mn}(\vk,\vq)n^{\mathrm{tot}}_{\vq}f^{\mathrm{tot}}_{n\vk}(1-f^{\mathrm{tot}}_{m,\vk+\vq})$ and $\Gamma_{mn}(\vk,\vq)(n^{\mathrm{tot}}_{\vq}+1)f^{\mathrm{tot}}_{m,\vk+\vq}(1-f^{\mathrm{tot}}_{n\vk})$, respectively, where $\Gamma_{mn}(\vk,\vq)$ is the transition rate from the electronic state $(n,\vk)$ to $(m,\vk+\vq)$ through the absorption of a boson with momentum $\vq$, which is given by
\begin{align}\label{eq:Gamma}
\Gamma_{mn}(\vk,\vq)=\frac{2\pi}{\hbar}|\mathcal M_{mn}(\vk,\vq)|^2\delta(\varepsilon_{m,\vk+\vq}-\varepsilon_{n\vk}-\hbar\omega_{\vq}).
\end{align}
Note that this term is proportional to the square of the coupling strength, $g^2$.
The net absorption rate is introduced as
\begin{align}
  &F_{mn}(\vk,\vq)=\notag\\
   &\quad\Gamma_{mn}(\vk,\vq)\left[n^{\mathrm{tot}}_{\vq}f^{\mathrm{tot}}_{n\vk}(1-f^{\mathrm{tot}}_{m,\vk+\vq})-(n^{\mathrm{tot}}_{\vq}+1)f^{\mathrm{tot}}_{m,\vk+\vq}(1-f^{\mathrm{tot}}_{n\vk})\right].
\end{align}
The collision integrals due to the scattering processes between electrons and bosonic modes are calculated from the net absorption rate.
For the electrons, there are two processes contributing to the collision integral: the scattering from $(n,\vk)$ to $(m,\vk+\vq)$ by absorbing a boson with momentum $\vq$, which decreases the electron occupation number with $(n,\vk)$, and the scattering from $(m,\vk-\vq)$ to $(n,\vk)$ by absorbing a boson with $\vq$, which increases the electron occupation number with $(n,\vk)$.
Thus, the collision integral for the electrons is given by~\cite{Cantrell1987,ProtikBroido2020}
\begin{align}
  I_{e,n\vk}=\frac{1}{N_c}\sum_{\vq, m}\left[F_{nm}(\vk-\vq,\vq)-F_{mn}(\vk,\vq)\right].
  \label{eq:collision_integral_e}
\end{align}
In a similar manner, the collision integral for the bosonic mode is given by
\begin{align}
  I_{p,\vq}=-\frac{1}{N_c}\sum_{\vk, mn}F_{mn}(\vk,\vq),
  \label{eq:collision_integral_p}
\end{align}
since boson absorption decreases the occupation of mode $\vq$. 

To linearize the collision integrals with respect to the external fields $\bm{E}$ and $\bm{X}$, we consider the deviation of the net absorption rate from the equilibrium value.
In the equilibrium case, the net absorption rate is zero.
This can be confirmed by using the relation $n_{\vq}f_{n\vk}(1-f_{m,\vk+\vq})=(n_{\vq}+1)f_{m,\vk+\vq}(1-f_{n\vk})$, which holds when the energy conservation $\varepsilon_{m,\vk+\vq}-\varepsilon_{n\vk}=\hbar\omega_{\vq}$ is satisfied.
We define this equilibrium quantity as
\begin{align}
  R_{mn}(\vk,\vq)=n_{\vq}f_{n\vk}(1-f_{m,\vk+\vq})=(n_{\vq}+1)f_{m,\vk+\vq}(1-f_{n\vk}).
\end{align}
Up to the first order of the external fields $\bm{E}$ and $\bm{X}$, the net absorption rate is determined by the change from the equilibrium value, $\delta F_{mn}(\vk,\vq)$, which is calculated from the deviation of the distribution functions $\delta f_{n\vk}$ and $\delta n_{\vq}$.
To simplify the expression, we introduce $\phi_{e,n\vk}$ and $\phi_{p,\vq}$ as
\begin{align}\label{eq:phi}
  \delta f_{n\vk}=f_{n\vk}(1-f_{n\vk})\phi_{e,n\vk},\qquad
  \delta n_{\vq}=n_{\vq}(1+n_{\vq})\phi_{p,\vq},
\end{align}
respectively.
Using these quantities, the change of the net absorption rate is represented as~\cite{Cantrell1987,Protik2020,ProtikBroido2020}
\begin{align}\label{eq:deltaF}
\delta F_{mn}(\vk,\vq)=\Gamma_{mn}(\vk,\vq) R_{mn}(\vk,\vq)\,\left(\phi_{e,n\vk}+\phi_{p,\vq}-\phi_{e,m,\vk+\vq}\right).
\end{align}
As a result, the collision integrals are linearized by replacing $F_{mn}(\vk,\vq)$ with $\delta F_{mn}(\vk,\vq)$ in Eqs.~\eqref{eq:collision_integral_e} and \eqref{eq:collision_integral_p}.
We introduce $l$-th order terms of $\phi_{e,n\vk}$, $\phi_{p,\vq}$, $I_{e,n\vk}$, and $I_{p,\vq}$ in the coupling strength $g$ as $\phi_{e,n\vk}^{(l)}$, $\phi_{p,\vq}^{(l)}$, $I_{e,n\vk}^{(l)}$, and $I_{p,\vq}^{(l)}$, respectively.
Since $\Gamma_{mn}(\vk,\vq)$ is proportional to $g^2$, $I_{e,n\vk}^{(2)}$ and $I_{p,\vq}^{(2)}$ are determined by $\phi_{e,n\vk}^{(0)}$ and $\phi_{p,\vq}^{(0)}$, while $I_{e,n\vk}^{(0)}$ and $I_{p,\vq}^{(0)}$ are zero.

Here, we expand the Boltzmann equations in Eqs.~\eqref{eq:be_e2} and \eqref{eq:be_p2} with respect to the coupling strength $g$, assuming that the electron-mode coupling is relatively weak in comparison with the relaxation rates $\tau_e^{-1}$ and $\tau_p^{-1}$.
We consider the case without the external electric field $\bm{E}$ as we focus on electric current generation by a temperature gradient.
The zeroth-order equations give the following relations:
\begin{align}\label{eq:phi0}
   \phi^{(0)}_{e,n\vk}=\frac{\tau_e\,\xi_{n\vk}\,\bm v_{n\vk}\cdot\vX}{\kB T^2},
  \qquad
\phi_{p,\vq}^{(0)}=\frac{\tau_p\,\hbar\omega_{\vq}\,\bm u_{\vq}\cdot\vX}{\kB T^2}.
\end{align}
Since the left-hand sides of the Boltzmann equations are used to determine the zeroth-order terms, the second-order equations are simply given by $\delta f_{n\vk}^{(2)}=\tau_e I_{e,n\vk}^{(2)}$ and $\delta n_{\vq}^{(2)}=\tau_p I_{p,\vq}^{(2)}$, where $\delta f_{n\vk}^{(l)}$ and $\delta n_{\vq}^{(l)}$ are the $l$-th order deviation terms of the distribution functions in the coupling strength $g$.
The collision integrals $I_{e,n\vk}^{(2)}$ and $I_{p,\vq}^{(2)}$ are evaluated using the zeroth-order
solutions $\phi_{e,n\vk}^{(0)}$ and $\phi_{p,\vq}^{(0)}$ in Eq.~\eqref{eq:phi0}.
The electric current density is calculated from the distribution function of electrons as
\begin{align}\label{eq:current}
  \bm{j}=-\frac{e}{N_c}\sum_{\vk,n}\bm v_{n\vk}\,\delta f_{n\vk}.
\end{align}
We introduce the linear thermoelectric conductivity tensor $\alpha_{ij}$ as
\begin{align}\label{eq:alpha}
  j_i=\sum_j\alpha_{ij}X_j=\sum_j\left(\alpha_{ij}^{(0)}+\alpha_{ij}^{(2)}\right)X_j,
\end{align}
where $\alpha_{ij}^{(0)}$ and $\alpha_{ij}^{(2)}$ are the zeroth- and second-order terms in $g$, respectively.
The zeroth-order term $\alpha_{ij}^{(0)}$ is calculated from $\delta f_{n\vk}^{(0)}$ using Eqs.~\eqref{eq:phi} and \eqref{eq:phi0} as
\begin{align}
  \alpha_{ij}^{(0)}=-\frac{e\tau_e}{\kB T^2N_c}\sum_{\vk,n}v_{n\vk}^i v_{n\vk}^j \xi_{n\vk} f_{n\vk}(1-f_{n\vk}),
\end{align}
which is the conventional thermoelectric conductivity in metals and obviously symmetric with respect to the indices $i$ and $j$.
The second-order term $\alpha_{ij}^{(2)}$ is defined as contributions from the second-order deviation of the distribution functions $\delta f_{n\vk}^{(2)}$.
Because the second-order collision integral $I_{e,n\vk}^{(2)}$ contains contributions from both $\phi_{p,\vq}^{(0)}$ and $\phi_{e,n\vk}^{(0)}$ in Eq.~\eqref{eq:deltaF}, $\alpha_{ij}^{(2)}$ is decomposed into two parts:
\begin{align}
  \alpha_{ij}^{(2)}=\alpha_{ij}^{\mathrm{drag}}+\alpha_{ij}^{\mathrm{el}},
\end{align}
where $\alpha_{ij}^{\mathrm{drag}}$ and $\alpha_{ij}^{\mathrm{el}}$  represent the mode-drag and electron-scattering contributions, which are the terms originating from $\phi_{p,\vq}^{(0)}$ and $\phi_{e,n\vk}^{(0)}$, respectively.
The mode-drag contribution is analogous to phonon drag, in which phonons driven out of equilibrium by a temperature gradient transfer momentum to electrons through scattering~\cite{Herring1954,Cantrell1987,Tsaousidou2001}.
Previous studies have discussed the role of phonon drag in the field-induced Nernst and thermal Hall effects in metallic strontium titanate~\cite{Jiang2022,Endo2024} and the possible contribution of magnon drag to the anomalous Nernst effect in ferromagnetic iron~\cite{Watzman2016}.
On the other hand, in the latter contribution, the electrons themselves are driven by the temperature gradient and are inelastically scattered by the bosonic mode~\cite{Fiorentini2016,Macheda2018,Protik2020,ProtikBroido2020,Protik2022}.
The explicit forms of $\alpha_{ij}^{\mathrm{drag}}$ and $\alpha_{ij}^{\mathrm{el}}$ are given by
\begin{align}\label{eq:alpha_drag}
  &\alpha_{ij}^{\mathrm{drag}}=
  \notag\\&
  -\frac{e\hbar\tau_e\tau_p}{\kB T^2}
  \sum_{mn}\int_{\vk}\int_{\vq}\Gamma_{mn}(\vk,\vq)R_{mn}(\vk,\vq)
  \left[\Delta \bm{v}_{mn}(\vk,\vq)\right]_i\omega_{\vq}u_{\vq,j},
\end{align}
and
\begin{align}\label{eq:alpha_el}
  &\alpha^{\mathrm{el}}_{ij}=
  \notag\\&
  \frac{e\tau_e^2}{\kB T^2}
  \sum_{mn}\int_{\vk}\int_{\vq}\Gamma_{mn}(\vk,\vq)R_{mn}(\vk,\vq)
   \left[\Delta \bm{v}_{mn}(\vk,\vq)\right]_i\left[\Delta\bm h_{mn}(\vk,\vq)\right]_j,
\end{align}
where 
$\Delta \bm{v}_{mn}(\vk,\vq)=\bm{v}_{m,\vk+\vq}-\bm{v}_{n\vk}$ is the change of the electron group velocity due to the scattering with a bosonic mode from $(n,\vk)$ to $(m,\vk+\vq)$, and $\Delta\bm h_{mn}(\vk,\vq)=\xi_{m,\vk+\vq}\bm v_{m,\vk+\vq}-\xi_{n\vk}\bm v_{n\vk}$ is the change of the heat current carried by an electron due to the scattering with a bosonic mode.
We replace the summation over momentum $\frac{1}{N_c}\sum_{\vk}$ with the integral over the Brillouin zone in the limit of $N_c\to \infty$ and introduce the integral notation $\int_{\vk}=\int_{\rm BZ}\frac{d\bm{k}}{(2\pi)^2}$, for simplicity.

We comment on Onsager's reciprocal relation, which is a fundamental relation for the thermoelectric conductivity tensor $\alpha_{ij}$.
As shown in Appendix~\ref{app:heat_current}, we calculate the heat current generation by an electric field, whose coefficient is given by $\tilde\alpha_{ij}$, and show that Onsager's reciprocal relation $\tilde\alpha_{ij}=T \alpha_{ji}$ is satisfied in our formulation up to the second order in the coupling strength $g$.
Note that the charge-neutral bosonic mode can carry heat current in addition to the electron while electrons are only driven by the electric field.
We find that the drag contribution in Eq.~\eqref{eq:alpha_drag} connects to the heat current carried by the bosonic mode in the presence of the electric field by Onsager's relation, while the contribution in Eq.~\eqref{eq:alpha_el} connects to the heat current carried by electrons.

Here, we focus on the antisymmetric part of the thermoelectric conductivity tensor $\alpha_{ij}$, which is defined as $\alpha_{ij,A}=\frac{\alpha_{ij}-\alpha_{ji}}{2}$.
In the following, we focus on $\alpha_{xy,A}$, and we denote it as $\alpha_A$ for simplicity.
The antisymmetric parts of Eqs.~\eqref{eq:alpha_drag} and \eqref{eq:alpha_el} are given by
\begin{align}\label{eq:alpha_drag_A}
&\alpha_A^{\mathrm{drag}}=
\notag\\&
-\frac{e\hbar\tau_e\tau_p}{2\kB T^2}
  \sum_{mn}\int_{\vk}\int_{\vq}\Gamma_{mn}(\vk,\vq)R_{mn}(\vk,\vq)\,
  \omega_{\vq}\left[\Delta \bm{v}_{mn}(\vk,\vq)\times\bm{u}_{\vq}\right]_z
\end{align}
and
\begin{align}\label{eq:alpha_el_A}
\alpha_A^{\mathrm{el}}=
-\frac{e\hbar\tau_e^2}{2\kB T^2}
  \sum_{mn}\int_{\vk}\int_{\vq}\Gamma_{mn}(\vk,\vq)R_{mn}(\vk,\vq)\,
  \omega_{\vq}\left(\bm{v}_{n\vk}\times \bm{v}_{m,\vk+\vq}\right)_z.
\end{align}
If the electron-mode coupling vertex $\mathcal M_{mn}(\vk,\vq)$ does not depend on $\vk$ and $\vq$, both $\alpha_A^{\mathrm{drag}}$ and $\alpha_A^{\mathrm{el}}$ vanish, which indicates that the momentum dependence of the electron-mode coupling is essential for the antisymmetric thermoelectric effect (see Appendix~\ref{app:vanishing_alpha_A}).
More generally, a nonzero antisymmetric response requires $|\mathcal M_{mn}(\vk,\vq)|^2$ to depend on the momenta
beyond their dependence through the energies $\varepsilon_{n\vk}$, $\varepsilon_{m,\vk+\vq}$, and $\hbar\omega_{\vq}$.

\section{Asymmetric scattering in antisymmetric thermoelectric conductivity}
\label{sec:asymmetric_scattering}

As discussed before, the antisymmetric thermoelectric conductivity $\alpha_A$ is nonzero only when the electron-mode coupling vertex $\mathcal M_{mn}(\vk,\vq)$ has momentum dependence in $\Gamma_{mn}(\vk,\vq)$.
To clarify the origin of the antisymmetric thermoelectric conductivity in detail, we focus on the intraband scattering process ($m=n$) and consider the small momentum transfer limit ($\vq\to0$).
Since $\Gamma_{mn}(\vk,\vq)$ is proportional to $|\mathcal M_{mn}(\vk,\vq)|^2$, we discuss the properties of $\Xi_n(\vk,\vk')=\bigl|\bm{w}_{n\vk'}^\dagger O \bm{w}_{n\vk}\bigr|^2$ with $O=O_{\mathrm{amp}}$ or $O_{\mathrm{rot}}$, which is introduced such that
\begin{align}
   |\mathcal M_{nn}(\vk,\vq)|^2=\frac{g^2\hbar}{2\omega_{\vq}}\Xi_n(\vk,\vk+\vq)
\end{align}
from Eq.~\eqref{eq:vertex}.
Since $O$ is a Hermitian matrix, we have $\Xi_n(\vk,\vk')=\Xi_n(\vk',\vk)$.
In addition, we introduce the forward scattering value, $\Xi_{n}^{(0)}(\vk)=\Xi_n(\vk,\vk)$, where the initial and final momenta are the same.
In the following, we omit the band index $n$ for simplicity.
We expand $\Xi(\vk,\vk+\vq)$ with respect to $\vq$ up to the second order as
\begin{align}
 \Xi(\vk,\vk+\vq)=\frac{\Xi^{(0)}(\vk)+\Xi^{(0)}(\vk+\vq)}{2}-\frac12 C_{ij}\,q_iq_j+\mathcal{O}(q^4),
 \label{eq:Fexp}
\end{align}
where $C_{ij}$ is the value at $\bar{\vk}=\vk+\vq/2$ of the second derivative $\frac{\partial^2\Xi(\vk,\vk')}{\partial k_i\partial k'_j}\big|_{\vk'=\vk=\bar{\vk}}$, which is a quantity determined by changing the initial and final momenta separately and is not determined solely by $\Xi^{(0)}$.
Note that $\bar{\vk}$ is the middle point of the initial and final momenta.
On the other hand, the first term in the right-hand side of Eq.~\eqref{eq:Fexp} is the average of the forward scattering values $\Xi^{(0)}$ at the initial and final momenta.
Thus, up to this order, the second term captures any directional dependence on $\vq$ beyond that determined by $\Xi^{(0)}$.
Note that as $\Xi$ is symmetric with respect to the initial and final momenta, the third-order term in the expansion of $\Xi(\vk,\vk+\vq)$ with respect to $\vq$ is zero when $\Xi$ is regarded as a function of the middle-point momentum $\bar{\vk}$ and the momentum transfer $\vq$.

Here, we decompose the momentum transfer into two components: one along the direction of the group velocity $\bar{\bm{v}}=\bm{v}_{\bar{\vk}}$ at $\bar{\vk}$, which we denote as $\hat{\bm{\mathsf{n}}}$, and the other perpendicular to it, which we denote as $\hat{\bm{\mathsf{t}}}=\hat{\bm z}\times\hat{\bm{\mathsf{n}}}$.
In the small $\vq$ limit, $\hat{\bm{\mathsf{n}}}$ corresponds to the normal direction of the Fermi surface, while $\hat{\bm{\mathsf{t}}}$ corresponds to the tangential direction.
Using these unit vectors, we define the components of the momentum transfer as $q_{\mathsf{n}}=\vq\cdot\hat{\bm{\mathsf{n}}}$ and $q_{\mathsf{t}}=\vq\cdot\hat{\bm{\mathsf{t}}}$.
In this definition, the energy change of the electron due to the scattering is given by 
\begin{align}\label{eq:energy_change}
  \varepsilon_{\vk+\vq}-\varepsilon_{\vk}=\hbar \bar{v} q_{\mathsf{n}} + \mathcal{O}(q^3).
\end{align}
Then, Eq.~\eqref{eq:Fexp} is rewritten as
\begin{align}
   \Xi(\vk,\vk+\vq)&=\frac{\Xi^{(0)}(\vk)+\Xi^{(0)}(\vk+\vq)}{2}
   \notag\\&\quad
   -C_{\mathsf{nt}}\,q_{\mathsf{n}}q_{\mathsf{t}}-\frac12\left( C_{\mathsf{nn}}\,q_{\mathsf{n}}^2+ C_{\mathsf{tt}}\,q_{\mathsf{t}}^2\right)+\mathcal{O}(q^4).
 \label{eq:skew}
\end{align}
The second term proportional to $C_{\mathsf{nt}}$ is an odd function with respect to $q_{\mathsf{t}}$.
This term corresponds to the asymmetric transition along the tangential direction of the Fermi surface, which can be nonzero even when the forward scattering value $\Xi^{(0)}$ is independent of momentum.
In this sense, this term is regarded as the ``skew-scattering'' contribution in the electron-mode scattering process.
Note that this is different from the conventional skew scattering in anomalous Hall effect, which is caused by the asymmetric scattering probability due to impurities~\cite{Smit1955,Smit1958,Sinitsyn2006}, because $\Xi(\vk,\vk')$ is symmetric with respect to the initial and final momenta $\vk$ and $\vk'$.
In the present case, the asymmetry depends on the direction of the momentum transfer $\vq$, and $q_{\mathsf{t}}$-odd terms can appear with $q_{\mathsf{n}}$.
Since $q_{\mathsf{n}}$ is related to the energy change of the electron, the skew-scattering contribution introduced here is nonzero only in inelastic scattering processes, in contrast to conventional skew scattering in the anomalous Hall effect, which can also occur in elastic scattering.

In addition to the contribution from $\Gamma_{mn}(\vk,\vq)$, we also consider parts explicitly including the group velocities in Eqs.~\eqref{eq:alpha_drag_A} and \eqref{eq:alpha_el_A} as momentum dependent contributions.
First, we focus on the drag contribution $\omega_{\vq}\left[\left(\bm{v}_{m,\vk+\vq}-\bm{v}_{n\vk}\right)\times\bm{u}_{\vq}\right]_z$ in Eq.~\eqref{eq:alpha_drag_A}.
We consider the single-band contribution with electron band $n$ and drop the band index as above. In the small $\vq$ limit, the group velocities of the initial and final states are approximated as $\bm{v}_{\vk} \approx\bar{\bm{v}}-\frac{1}{2}K\vq$ and $\bm{v}_{\vk+\vq} \approx\bar{\bm{v}}+\frac{1}{2}K\vq$, where
$K_{ij}$ is the curvature of the band at the center momentum of $\vk$ and $\vk+\vq$, whose component $K_{ij}$ is defined as the value of $\hbar^{-1}\partial^2\varepsilon_{\vk}/\partial k_i\partial k_j\big|_{\vk=\bar{\vk}}$.
From the dispersion relation of the bosonic mode, which is expanded as $\omega_{\vq}^2=\Delta^2+\Omega^2q^2+\mathcal{O}(q^4)$, the group velocity is written as $\bm{u}_{\vq}=\Omega^2\vq/\omega_{\vq} + \mathcal{O}(q^3)$.
Using this expansion, we obtain the leading order term of the drag contribution in the small $\vq$ limit as
\begin{align}\label{eq:drag_expansion}
  &\omega_{\vq}\left[\left(\bm{v}_{\vk+\vq}-\bm{v}_{\vk}\right)\times\bm{u}_{\vq}\right]_z\notag\\
  &\quad = \Omega^2\left(K_{\mathsf{nn}}-K_{\mathsf{tt}}\right)q_{\mathsf{n}}q_{\mathsf{t}}
  +\Omega^2K_{\mathsf{nt}}\left(q_{\mathsf{t}}^2-q_{\mathsf{n}}^2\right)+\mathcal{O}(q^4).
\end{align}
The first term of the right-hand side is an odd function with respect to the tangential component of the momentum transfer $q_{\mathsf{t}}$, while the second term is an even function.

Next, we focus on the electron-scattering contribution given in Eq.~\eqref{eq:alpha_el_A}.
In a similar manner to the drag contribution, the velocity-dependent part is expanded in the small $\vq$ limit as
\begin{align}\label{eq:el_expansion}
  \omega_{\vq}\left(\bm{v}_{\vk}\times\bm{v}_{\vk+\vq}\right)_z =\bar{v}^2 K_{\mathsf{tt}}q_{\mathsf{n}}q_{\mathsf{t}}+ \bar{v}^2K_{\mathsf{nt}}q_{\mathsf{n}}^2+\mathcal{O}(q^4),
\end{align}
where we use the relations $\left(\bm{v}_{\vk}\times\bm{v}_{\vk+\vq}\right)_z=\left(\bar{\bm{v}}\times K\bm{q}\right)_z+\mathcal{O}(q^3)$ and the energy conservation relation $\omega_{\vq}=\left(\varepsilon_{\vk+\vq}-\varepsilon_{\vk}\right)/\hbar= \bar{v} q_{\mathsf{n}} + \mathcal{O}(q^3)$ using Eq.~\eqref{eq:energy_change}.
The first term of the right-hand side is an odd function with respect to $q_{\mathsf{t}}$, while the second term is an even function, similar to the drag contribution in Eq.~\eqref{eq:drag_expansion}.
In addition, the first term is proportional to $K_{\mathsf{tt}}$, which corresponds to the curvature of the Fermi surface.

Using the above expressions, we discuss the origin of the antisymmetric thermoelectric conductivity $\alpha_A$ in the small $\vq$ limit within the intraband scattering process by focusing on the skew-scattering contribution proportional to $C_{\mathsf{nt}}$ in Eq.~\eqref{eq:skew}.
First, we consider the drag contribution in Eq.~\eqref{eq:alpha_drag_A}.
The integrand of the momentum integrals in this expression is given by the product of Eq.~\eqref{eq:skew}, Eq.~\eqref{eq:drag_expansion}, and a third factor that includes the delta function in Eq.~\eqref{eq:Gamma} and $R(\bm{k},\bm{q})$.
In the small $\vq$ limit, this factor is determined by $q_{\mathsf{n}}$ and $|\vq|$ and is an even function of $q_{\mathsf{t}}$, and hence, the $q_{\mathsf{t}}$-even parts in the product of Eq.~\eqref{eq:skew} and Eq.~\eqref{eq:drag_expansion} only contribute to the integral over $q_{\mathsf{t}}$.
The skew-scattering contribution comes from the second term in the right-hand side of Eq.~\eqref{eq:skew} and the first term in the right-hand side of Eq.~\eqref{eq:drag_expansion}.
Combining these two factors in the single-band approximation gives the leading skew-scattering contribution to the drag term in the small-$\vq$ limit,
\begin{widetext}
\begin{align}
\alpha_{A,\mathrm{skew}}^{\mathrm{drag}}=\frac{e\hbar\pi g^2 \tau_e\tau_p}{2\kB T^2}
  \int_{\vk}\int_{\vq}\frac{\Omega^2}{\omega_{\vq}}
  \delta(\varepsilon_{\vk+\vq}-\varepsilon_{\vk}-\hbar\omega_{\vq})
  n_{\vq}f_{\vk}(1-f_{\vk+\vq})
  C_{\mathsf{nt}}\left(K_{\mathsf{nn}}-K_{\mathsf{tt}}\right)q_{\mathsf{n}}^2q_{\mathsf{t}}^2
\end{align}
Assuming that thermally relevant momenta lie in the small-$\vq$ regime and $\bar v>\Omega$ on the Fermi surface, we calculate the integrals as
\begin{align}
  \alpha^{\rm drag}_{A,\rm skew}=\frac{e g^2 \kB^4T^3\tau_e\tau_p}{16 \pi^3 \hbar^5 \Omega}\oint_{\rm FS}d\ell \frac{C_{\mathsf{nt}}(K_{\mathsf{nn}}-K_{\mathsf{tt}})}{\bar{v}^4}\sqrt{1-\frac{\Omega^2}{\bar{v}^2}}\Phi\left(\frac{\hbar\Delta}{\kB T\sqrt{1-\Omega^2/\bar v^2}}\right),
  \label{eq:alpha_drag_A_skew}
\end{align}
where $\Phi(x)=\int_{x}^{\infty} y^3\sqrt{y^2-x^2}\frac{e^y}{(e^y-1)^2}dy$ is a dimensionless function and the integral $\oint_{\rm FS}d\ell $ is taken along the Fermi surface.
Note that $C$, $K$, and $\bar v$ are functions of the momentum $\bar{\vk}$, and $\ell$ is the component along the Fermi surface.
The components of $\bar{\vk}$ perpendicular to the Fermi surface are set to the value of the Fermi surface.
The detailed calculation of the integrals is shown in Appendix~\ref{app:integral}.
The function $\Phi(x)$ is a monotonically decreasing function of $x$ from $\Phi(0)=\frac{4\pi^4}{15}$ to $\Phi(\infty)=0$ with increasing $x$.
This feature indicates that the skew-scattering contribution is suppressed when the energy gap $\hbar\Delta$ of the bosonic mode is larger than the thermal energy $\kB T$.
When the temperature satisfies the condition $\hbar\Delta\ll\kB T\sqrt{1-\Omega^2/\bar v^2}$, we have $\Phi(0)=\frac{4\pi^4}{15}$, and hence, the above expression is simplified as
\begin{align}
  \alpha^{\rm drag}_{A,\rm skew}\approx\frac{e\pi g^2 \kB^4T^3\tau_e\tau_p}{60 \hbar^5 \Omega}\oint_{\rm FS}d\ell \frac{C_{\mathsf{nt}}(K_{\mathsf{nn}}-K_{\mathsf{tt}})}{\bar{v}^4}\sqrt{1-\frac{\Omega^2}{\bar{v}^2}},
  \label{eq:alpha_drag_A_skew_approx}
\end{align}
From this expression, the skew-scattering contribution to the drag term is proportional to $T^3$ when the chemical potential is fixed to the Fermi energy.

In a similar manner, we can also introduce the skew-scattering contribution to the electron-scattering term in Eq.~\eqref{eq:alpha_el_A} as
\begin{align}
\alpha_{A,\mathrm{skew}}^{\mathrm{el}}=\frac{e\hbar\pi g^2\tau_e^2}{2\kB T^2}
  \int_{\vk}\int_{\vq}\frac{\bar{v}^2}{\omega_{\vq}}
  \delta(\varepsilon_{\vk+\vq}-\varepsilon_{\vk}-\hbar\omega_{\vq})
  n_{\vq}f_{\vk}(1-f_{\vk+\vq})
  C_{\mathsf{nt}} K_{\mathsf{tt}}q_{\mathsf{n}}^2q_{\mathsf{t}}^2,
\end{align}
which is approximately calculated as
\begin{align}
  \label{eq:alpha_el_A_skew}
  \alpha^{\rm el}_{A,\rm skew}
  &=\frac{e g^2 \kB^4T^3\tau_e^2}{16\pi^3 \hbar^5 \Omega^3}\oint_{\rm FS}d\ell \frac{C_{\mathsf{nt}}K_{\mathsf{tt}}}{\bar{v}^2}\sqrt{1-\frac{\Omega^2}{\bar{v}^2}}\Phi\left(\frac{\hbar\Delta}{\kB T\sqrt{1-\Omega^2/\bar v^2}}\right)
\end{align}
\end{widetext}
This expression is also represented by the function $\Phi(x)$ as in Eq.~\eqref{eq:alpha_drag_A_skew}, indicating that this is also suppressed when the energy gap $\hbar \Delta$ of the bosonic mode becomes larger than the thermal energy $\kB T$.
For $\Omega\ll\bar{v}$, the skew-scattering contributions to the mode-drag and electron-scattering terms scale as $\Omega^{-1}$ and $\Omega^{-3}$, respectively, and hence, their ratio $\alpha_{A,\mathrm{skew}}^{\mathrm{drag}}/\alpha_{A,\mathrm{skew}}^{\mathrm{el}}$ scales as $\Omega^2$.

In the above discussion, we focus on the skew scattering in the intraband scattering process in the small $\vq$ limit, which comes from the second term in the right-hand side of Eq.~\eqref{eq:skew}.
This term describes the asymmetric scattering along the tangential direction at each momentum on the Fermi surface.
On the other hand, the other terms can contribute to the antisymmetric thermoelectric conductivity $\alpha_A$ due to, for example, the asymmetry of the band structure.
Therefore, we need to perform the numerical calculation of $\alpha_A$ to clarify whether the skew-scattering contribution is dominant in the total antisymmetric thermoelectric conductivity or not, which is discussed in the next section.

\section{Numerical results}
\label{sec:result}

\begin{figure}[t]
\begin{center}
\includegraphics[width=\columnwidth,clip]{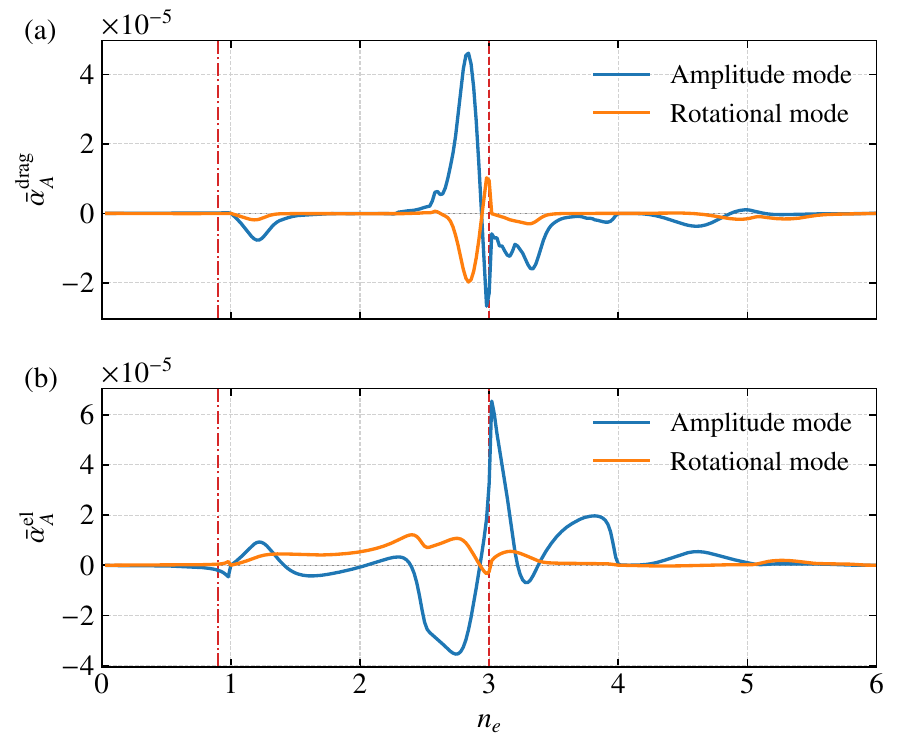}
\caption{
Filling dependence of the antisymmetric thermoelectric conductivities (a) $\bar{\alpha}_A^{\mathrm{drag}}$ and (b) $\bar{\alpha}_A^{\mathrm{el}}$ for the cases of electrons coupled with amplitude and rotational modes at $\kB T/t_{ss}=0.01$.
The red dash-dotted and dashed vertical lines mark $n_e=0.9$ and $3$, respectively.
The other parameters are set to those in Fig.~\ref{fig:band}.
}
\label{fig:nescan}
\end{center}
\end{figure}

In this section, we show the numerical results of the antisymmetric thermoelectric conductivity $\alpha_A$ calculated from Eqs.~\eqref{eq:alpha_drag_A} and \eqref{eq:alpha_el_A}.
Since the expressions of $\alpha_A$ are calculated up to the second order of the coupling strength $g$ in the present formulation and are proportional to $g^2$, we introduce $\bar{\alpha}_A^{\mathrm{drag}}=\frac{\hbar t_{ss}}{e\kB g^2\tau_e\tau_p}\alpha_A^{\mathrm{drag}}$ and $\bar{\alpha}_A^{\mathrm{el}}=\frac{\hbar t_{ss}}{e\kB g^2\tau_e^2}\alpha_A^{\mathrm{el}}$ as the dimensionless coefficients.
The chemical potential $\mu$ is determined to fix the filling $n_e$ at each temperature.
In the following calculations, we have performed the momentum integrals in Eqs.~\eqref{eq:alpha_drag_A} and \eqref{eq:alpha_el_A} numerically with a $3072^2$ $\vk$-point mesh and a $1024^2$ $\vq$-point mesh in the Brillouin zone and confirmed that the results are converged with respect to the mesh size.
For each $\vq$, we evaluate the $\vk$ integral containing the delta function in Eq.~\eqref{eq:Gamma} using a triangular method~\cite{Kurganskii1985,Protik2022} without artificial broadening.

Figure~\ref{fig:nescan} shows the filling dependence of $\bar{\alpha}_A^{\mathrm{drag}}$ and $\bar{\alpha}_A^{\mathrm{el}}$ for the cases of electrons coupled with amplitude and rotational modes up to the half filling ($n_e=6$).
These two quantities change their signs and magnitudes strongly depending on the filling.
In particular, around the filling of $n_e=3$, the magnitudes of $\bar{\alpha}_A^{\mathrm{drag}}$ and $\bar{\alpha}_A^{\mathrm{el}}$ in the system with electrons coupled with amplitude modes are relatively larger than those in other filling regions.
At this filling, the Fermi energy lies near the band touching point in a region of large DOS, as shown in Fig.~\ref{fig:band}(a), which suggests that the interband scattering process contributes significantly to the mode-drag response at low temperatures, which will be confirmed later.
This feature is specific to the present model.
We constructed this minimal model based on the previous study of thermopolarization~\cite{Nasu2022}.

\begin{figure}[t]
\begin{center}
\includegraphics[width=\columnwidth,clip]{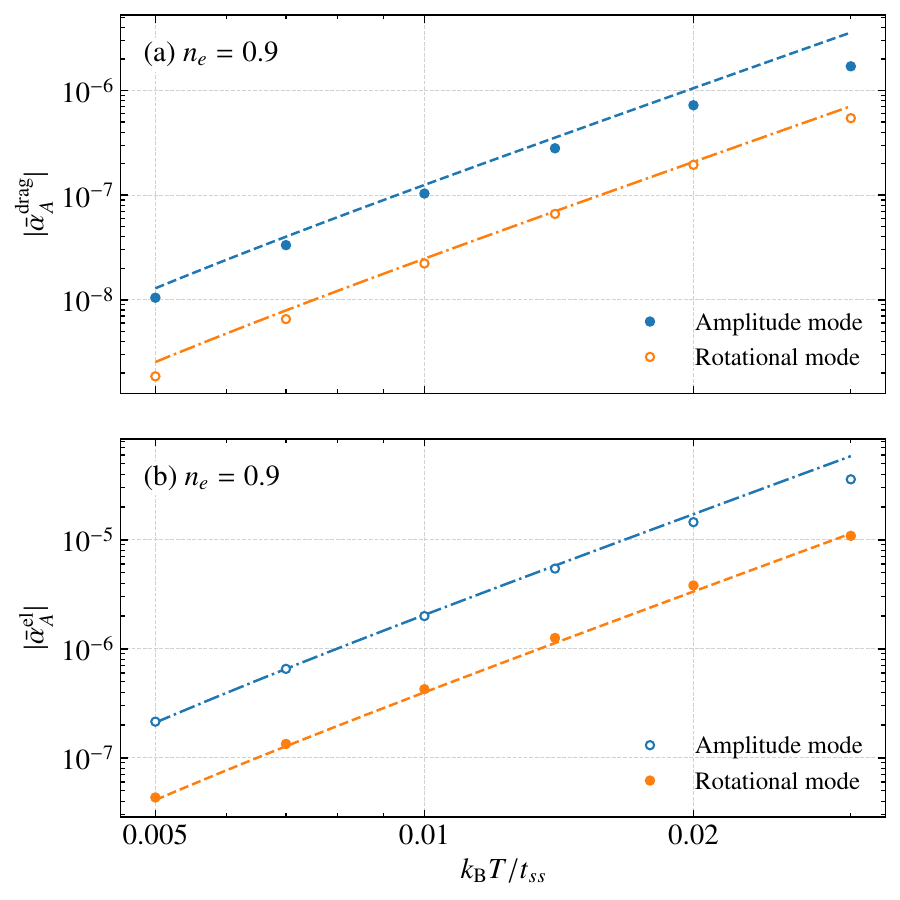}
\caption{
Temperature dependence of the magnitudes of (a) $\bar{\alpha}_A^{\mathrm{drag}}$ and (b) $\bar{\alpha}_A^{\mathrm{el}}$ for the amplitude and rotational modes at $n_e=0.9$.
The other parameters are set to those in Fig.~\ref{fig:band}.
Filled and open symbols indicate positive and negative values, respectively.
Dashed and dash-dotted lines show the positive and negative skew-scattering contributions, respectively, which are calculated from Eqs.~\eqref{eq:alpha_drag_A_skew} and \eqref{eq:alpha_el_A_skew}.
}
\label{fig:Tdep_full}
\end{center}
\end{figure}

To examine the role of intraband scattering, we calculate $\bar{\alpha}_A^{\mathrm{drag}}$ and $\bar{\alpha}_A^{\mathrm{el}}$ at the filling of $n_e=0.9$, where only one band crosses the Fermi energy, as shown in Fig.~\ref{fig:band}(a).
Figure~\ref{fig:Tdep_full} shows the temperature dependence of $\bar{\alpha}_A^{\mathrm{drag}}$ and $\bar{\alpha}_A^{\mathrm{el}}$ for the cases of electrons coupled with amplitude and rotational modes.
These two quantities increase with increasing temperature but the signs depend on the type of the mode.
The dashed and dash-dotted lines in Fig.~\ref{fig:Tdep_full} show the skew-scattering contributions calculated from Eqs.~\eqref{eq:alpha_drag_A_skew} and \eqref{eq:alpha_el_A_skew}.
For both modes, the skew-scattering approximation captures the temperature dependence of the mode-drag contribution but overestimates its magnitude [Fig.~\ref{fig:Tdep_full}(a)].
For the electron-scattering contribution, the approximation reproduces both the temperature dependence and the magnitude at low temperatures [Fig.~\ref{fig:Tdep_full}(b)].

\begin{figure*}[t]
\begin{center}
\includegraphics[width=2\columnwidth,clip]{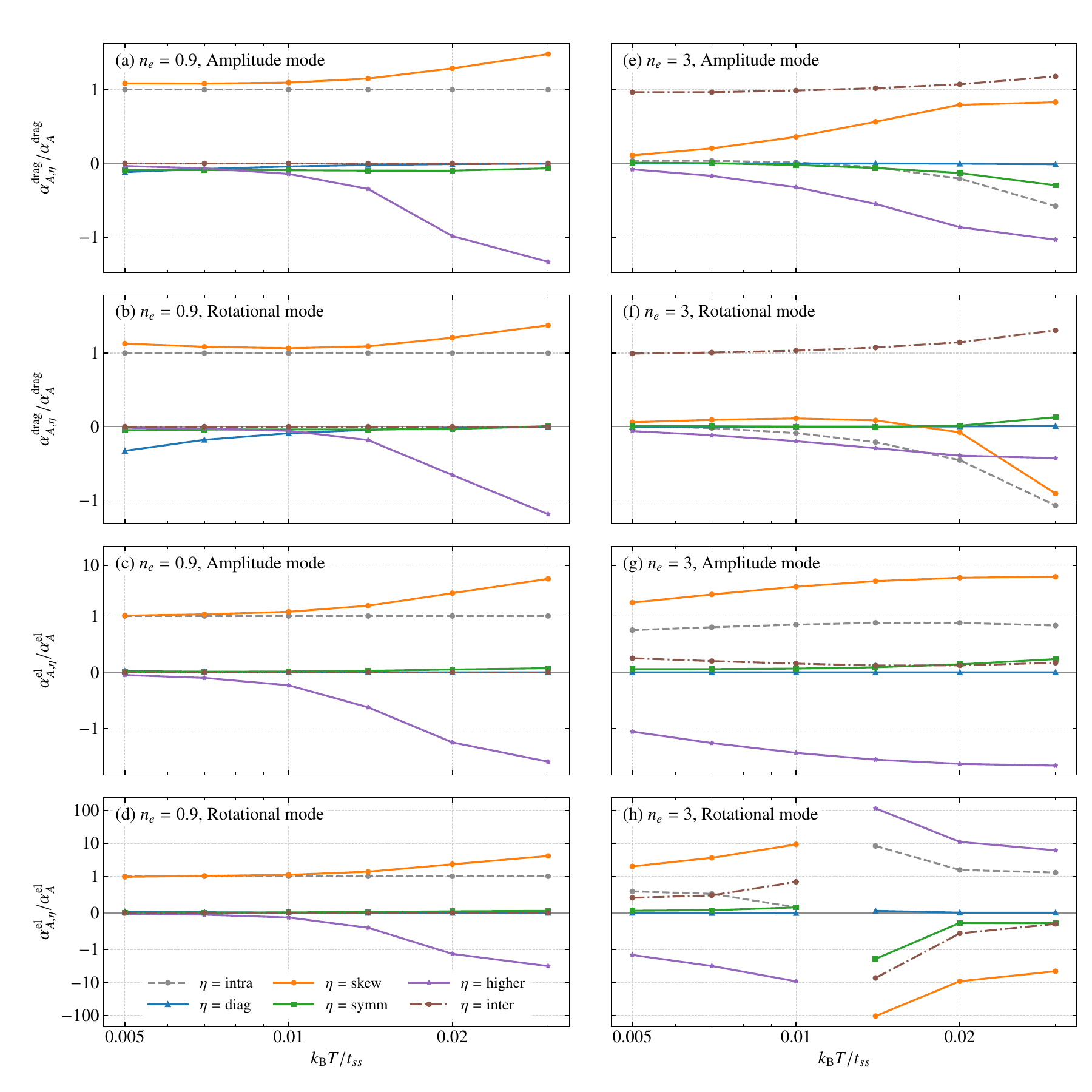}
\caption{
  (a)--(d) Temperature dependence of the ratios of the intraband contributions from the diagonal, skew, symmetric quadratic, and higher-order $\vq$ terms and the interband contribution to the total for (a) the mode-drag contribution for the system with amplitude mode, (b) the mode-drag contribution for the system with rotational mode, (c) the electron-scattering contribution for the system with amplitude mode, and (d) the electron-scattering contribution for the system with rotational mode at $n_e=0.9$.
  (e)--(h) Corresponding results for $n_e=3$.
  The other parameters are set to those in Fig.~\ref{fig:band}.
  The vertical axis is linear from $-1$ to $1$ and logarithmic outside this range.
}
\label{fig:Tdep_split_ratio}
\end{center}
\end{figure*}

To clarify the origin of the antisymmetric thermoelectric conductivity in detail, we decompose $\bar{\alpha}_A^{\mathrm{drag}}$ and $\bar{\alpha}_A^{\mathrm{el}}$ into the intraband and interband contributions as $\alpha_{A}^{\mathrm{drag/el}}=\alpha_{A,\mathrm{intra}}^{\mathrm{drag/el}}+\alpha_{A,\mathrm{inter}}^{\mathrm{drag/el}}$.
Moreover, we further decompose the intraband contributions $\alpha_{A,\mathrm{intra}}^{\mathrm{drag/el}}$ into the contributions from the diagonal, skew, symmetric quadratic, and higher-order terms in the small $\vq$ expansion of $\Xi_n(\vk,\vk+\vq)$ as $\alpha_{A,\mathrm{intra}}^{\mathrm{drag/el}}=\alpha_{A,\mathrm{diag}}^{\mathrm{drag/el}}+\alpha_{A,\mathrm{skew}}^{\mathrm{drag/el}}+\alpha_{A,\mathrm{symm}}^{\mathrm{drag/el}}+\alpha_{A,\mathrm{higher}}^{\mathrm{drag/el}}$ where $\alpha_{A,\mathrm{diag}}^{\mathrm{drag/el}}$, $\alpha_{A,\mathrm{symm}}^{\mathrm{drag/el}}$, and $\alpha_{A,\mathrm{higher}}^{\mathrm{drag/el}}$ originate from the first, third, and $\mathcal{O}(q^4)$ terms of Eq.~\eqref{eq:skew}, respectively.
Figures~\ref{fig:Tdep_split_ratio}(a)--\ref{fig:Tdep_split_ratio}(d) show the temperature dependence of their ratios to the total $\bar{\alpha}_A^{\mathrm{drag}}$ and $\bar{\alpha}_A^{\mathrm{el}}$ for the cases of electrons coupled with amplitude and rotational modes at $n_e=0.9$.
All four quantities are dominated by the intraband contribution in a wide temperature range, and the interband contribution is relatively small.
Within the intraband contribution, the skew scattering plays an important role but $\alpha_{A,\mathrm{skew}}^{\mathrm{drag}}/\alpha_{A}^{\mathrm{drag}}$ is not close to unity even at low temperatures for the mode-drag case, as shown in Fig.~\ref{fig:Tdep_split_ratio}(a) and \ref{fig:Tdep_split_ratio}(b).
At higher temperatures, the ratio of the higher-order terms to the total increases with the sign opposite to that of the skew-scattering contribution due to the breakdown of the small $\vq$ approximation by the thermal excitation of the bosonic mode.
On the other hand, at lower temperatures, the diagonal contribution becomes relatively large, which prevents us from concluding that skew scattering dominates.

Next, we discuss the electron-scattering contribution to the antisymmetric thermoelectric conductivity.
As shown in Fig.~\ref{fig:Tdep_split_ratio}(c) and \ref{fig:Tdep_split_ratio}(d), the ratio of the skew-scattering contribution $\alpha_{A,\mathrm{skew}}^{\mathrm{el}}/\alpha_{A}^{\mathrm{el}}$ is close to unity in the low temperature region while it deviates from unity at higher temperatures.
At low temperatures, the other contributions are relatively small, indicating that the electron-scattering contribution is approximately given by the skew-scattering contribution $\alpha_{A,\mathrm{skew}}^{\mathrm{el}}$.
The present discussion is also consistent with the temperature dependence of $\bar{\alpha}_A^{\mathrm{drag}}$ and $\bar{\alpha}_A^{\mathrm{el}}$ in Fig.~\ref{fig:Tdep_full}, where 
$\bar{\alpha}_A^{\mathrm{el}}$ is well reproduced by the skew-scattering contribution in a low temperature region while $\bar{\alpha}_A^{\mathrm{drag}}$ is not.

Thus far, we have focused on the electron filling $n_e=0.9$, where the single band approximation is valid.
To clarify multiband effects, we also calculate the antisymmetric thermoelectric conductivity at $n_e=3$, where the Fermi energy is located around the band touching point as shown in Fig.~\ref{fig:band}(a).
Figures~\ref{fig:Tdep_split_ratio}(e)--\ref{fig:Tdep_split_ratio}(h) show the temperature dependence of the ratios of contributions to the total for the cases of electrons coupled with amplitude and rotational modes at $n_e=3$.
For the mode-drag case, $\alpha_{A,\mathrm{inter}}^{\mathrm{drag}}/\alpha_{A}^{\mathrm{drag}}$ is almost unity in the low temperature region, indicating that the antisymmetric thermoelectric conductivity is dominated by the interband contribution.
On the other hand, for the electron-scattering contribution, the relative importance of intraband and interband scattering depends on the mode and temperature.
This difference can be partly understood from the velocity factors in Eqs.~\eqref{eq:alpha_drag_A} and \eqref{eq:alpha_el_A}.
For interband scattering near the band touching point, the small group velocity in the nearly flat lower band can reduce the cross product in Eq.~\eqref{eq:alpha_el_A}, while the velocity difference in Eq.~\eqref{eq:alpha_drag_A} can remain sizable.
For the rotational mode, $\bar{\alpha}_A^{\mathrm{el}}$ changes sign between $\kB T/t_{ss}=0.010$ and $0.014$ [Fig.~\ref{fig:Tdep_split_ratio}(h)], mainly due to the competition between the skew-scattering and higher-order contributions, which have opposite signs.

\begin{figure}[t]
\begin{center}
\includegraphics[width=\columnwidth,clip]{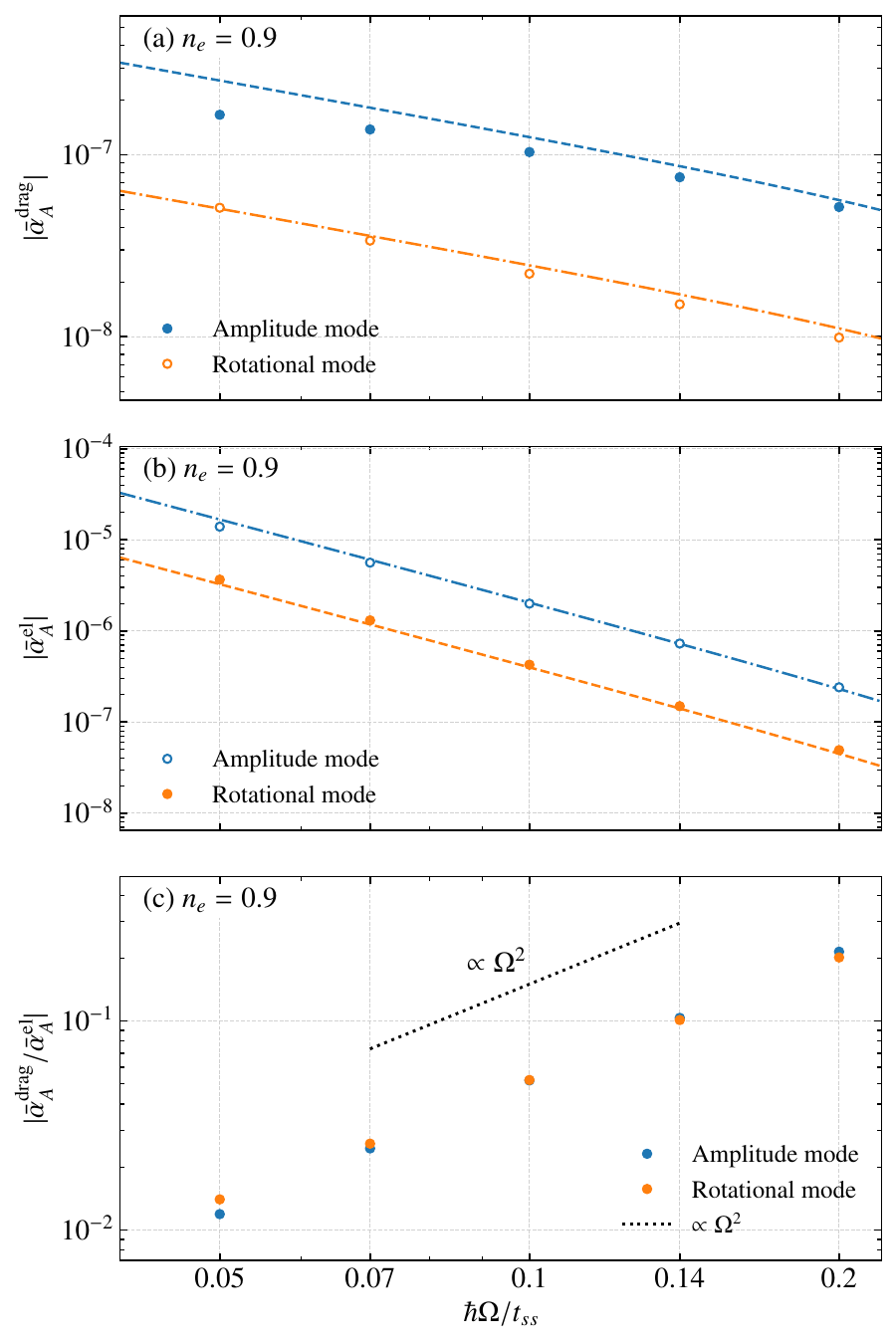}
\caption{
$\Omega$ dependence of the magnitudes of (a) $\bar{\alpha}_A^{\mathrm{drag}}$, (b) $\bar{\alpha}_A^{\mathrm{el}}$, and (c) their ratio for the amplitude and rotational modes at $n_e=0.9$ and $\kB T/t_{ss}=0.01$.
The other parameters are set to those in Fig.~\ref{fig:band}.
In (a) and (b), filled and open symbols indicate positive and negative values, respectively, and dashed and dash-dotted lines show positive and negative skew-scattering contributions, respectively.
The dotted line in (c) indicates $\Omega^2$ scaling.
}
\label{fig:Omegadep_full}
\end{center}
\end{figure}

We present the dependence of the antisymmetric thermoelectric conductivity on the mode bandwidth parameter $\Omega$ in Figs.~\ref{fig:Omegadep_full}(a) and \ref{fig:Omegadep_full}(b) at $n_e=0.9$.
While the deviation from the skew-scattering contribution is relatively large for the amplitude-mode drag contribution at small $\Omega$, the electron-scattering case is well reproduced by the skew-scattering contribution in a wide range of $\Omega$ for both modes.
As discussed in Sec.~\ref{sec:asymmetric_scattering}, the skew-scattering contributions to the mode-drag and electron-scattering terms are roughly proportional to $\Omega^{-1}$ and $\Omega^{-3}$, respectively, for $\Omega\ll\bar v$ within the small-momentum-transfer regime, and hence, the ratio of the two contributions is expected to be proportional to $\Omega^2$.
Figure~\ref{fig:Omegadep_full}(c) shows the $\Omega$ dependence of the ratio $|\bar{\alpha}_{A}^{\mathrm{drag}}/\bar{\alpha}_{A}^{\mathrm{el}}|$.
We find that this ratio is approximately proportional to $\Omega^2$ over the range shown, which is consistent with the discussion in Sec.~\ref{sec:asymmetric_scattering}.

\begin{figure}[t]
\begin{center}
\includegraphics[width=\columnwidth,clip]{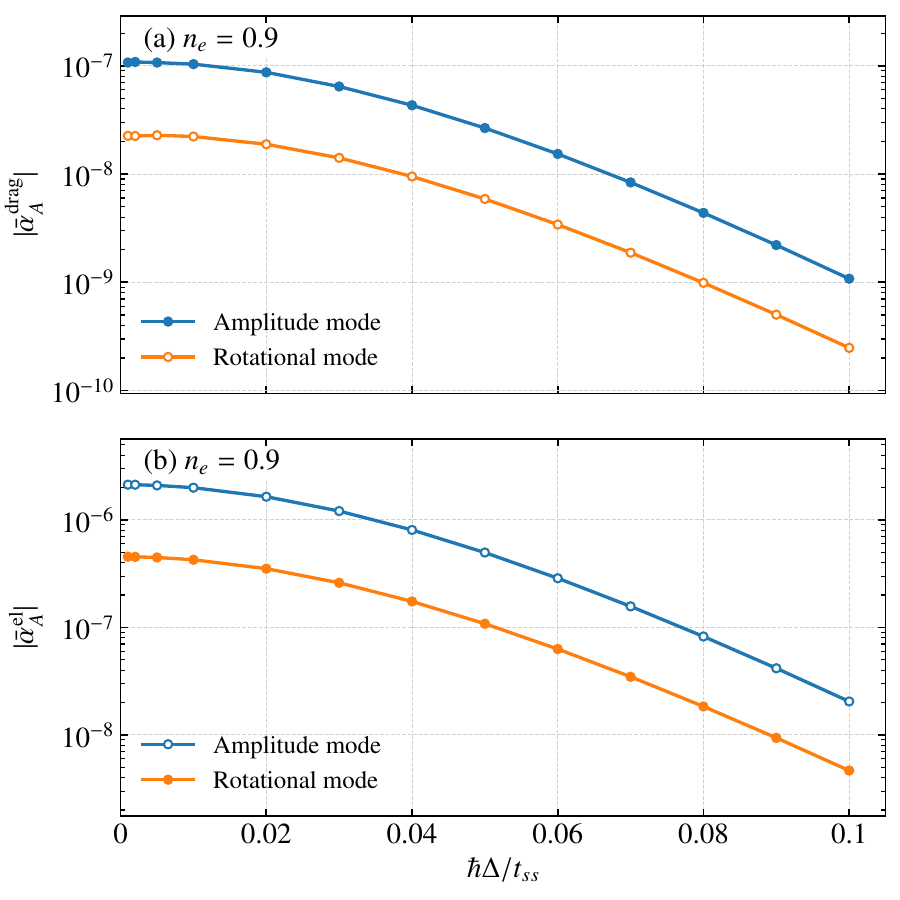}
\caption{
$\Delta$ dependence of the magnitudes of (a) $\bar{\alpha}_A^{\mathrm{drag}}$ and (b) $\bar{\alpha}_A^{\mathrm{el}}$ for the cases of electrons coupled with amplitude and rotational modes at $n_e=0.9$ and $\kB T/t_{ss}=0.01$.
The other parameters are set to those in Fig.~\ref{fig:band}.
Filled and open symbols indicate positive and negative values, respectively.
}
\label{fig:Deltadep}
\end{center}
\end{figure}

We also show the dependence of the antisymmetric thermoelectric conductivity on the mode gap $\Delta$ in Fig.~\ref{fig:Deltadep} at $n_e=0.9$ and $\kB T/t_{ss}=0.01$.
For both the mode-drag and electron-scattering cases, the magnitudes of $\bar{\alpha}_A^{\mathrm{drag}}$ and $\bar{\alpha}_A^{\mathrm{el}}$ increase with decreasing $\Delta$ and saturate below $\hbar\Delta/t_{ss}\approx 0.01$ corresponding to the energy scale of the temperature.
This trend is consistent with the discussion for the skew-scattering contributions in Eqs.~\eqref{eq:alpha_drag_A_skew} and \eqref{eq:alpha_el_A_skew}, where they are suppressed when the energy gap $\hbar\Delta$ of the bosonic mode is larger than the thermal energy $\kB T$ due to the functional form of $\Phi(x)$.
The larger response found for $\hbar\Delta\lesssim k_{\mathrm B}T$ is qualitatively consistent with the enhancement of antisymmetric thermopolarization near a phase boundary in a model of a ferroaxial insulator~\cite{Nasu2022}.

\section{Discussion}
\label{sec:discussion}

In this section, we discuss the relation between the nonzero antisymmetric thermoelectric conductivity $\alpha_A$ and the symmetry of the present system.
At $G=0$ corresponding to the absence of the ferroaxial order, the system has $\mathrm{D}_{4h}$ ($4/mmm$) symmetry, while at $G\ne 0$, the symmetry is reduced to $\mathrm{C}_{4h}$ ($4/m$).
This symmetry lowering breaks mirror symmetries with respect to planes containing the $z$ axis~\cite{Inda2025}.
The vertical mirror symmetries or two-fold rotation axes in the $xy$ plane prohibit the antisymmetric thermoelectric conductivity $\alpha_A$, and $\alpha_A$ can be nonzero when these symmetries are broken by the ferroaxial order with $G\ne 0$.
Here, introducing the vector representation of the antisymmetric thermoelectric conductivity $\bm{\alpha}_A=(\alpha_{yz,A},\alpha_{zx,A},\alpha_{xy,A})$ with $\alpha_{ij,A}=(\alpha_{ij}-\alpha_{ji})/2$, we can see that $\bm{\alpha}_A$ is an axial vector because the electric current density $\bm{j}_A$ generated by the antisymmetric component is given by $\bm{j}_A=\bm{\alpha}_A\times \bm{\nabla} T$ with the polar vectors $\bm{j}_A$ and $\bm{\nabla} T$.
In general, the symmetry lowering associated with the ferroaxial order allows the appearance of an axial vector, and hence, the nonzero antisymmetric thermoelectric conductivity $\alpha_A$ can be an indicator of the ferroaxial order.
However, nonzero $\alpha_A$ is not guaranteed by such symmetry lowerings, and a microscopic origin should be proposed separately~\cite{Nam2026_arxiv}.
Within the Boltzmann framework used here, the emergence of $\alpha_A$ requires contributions beyond elastic scattering~\cite{Schattner2016,Nam2026_arxiv}, and in the present model, we have demonstrated that the coupling between electrons and the polarization mode is a microscopic origin of the antisymmetric thermoelectric conductivity.
In addition to the electron-mode coupling considered in the present study, electron-electron interactions can also be a microscopic origin of the antisymmetric thermoelectric conductivity, and it is an interesting future problem to investigate how nonzero $\alpha_A$ can be generated in models including electron correlations.

Since the antisymmetric thermoelectric conductivity is the electric current response to the temperature gradient, metals with ferroaxial order can be candidate materials for a nonzero $\alpha_A$.
Examples of ferroaxial metals among layered transition metal dichalcogenides include 1T-TaS$_2$ in its nearly commensurate charge density wave phase~\cite{Luo2021,Liu2023,Barantani2026} and $4H_b$-TaS$_2$ in its commensurate charge density wave phase~\cite{Yang2025,Barantani2026}.
Ferroaxial order has also been reported in the charge density wave phase of 1T-TiSe$_2$~\cite{Edwards2026_arxiv,Jiang2026_arxiv}.
Furthermore, recent first-principles calculations have predicted an intrinsic longitudinal Hall effect linear in the applied magnetic field in metals with axial point groups such as Ni$_4$W with the point group $\mathrm{C}_{4h}$ ($4/m$), as in the ferroaxial phase of our model, and Ni$_3$P with $\mathrm{S}_{4}$ ($\bar{4}$)~\cite{Chatzikyriakou2026_arxiv}.
Our numerical results suggest that a small polarization-mode gap can favor a larger $|\alpha_A|$ in the ferroaxial phase.
This motivates measurements of $\alpha_A$ on the ordered side of a ferroaxial transition where a polarization mode softens.
The magnitude of the response also depends on the strength of the ferroaxial order and on the electron and mode relaxation times, and hence, material-specific calculations are necessary to predict the behavior of $\alpha_A$ in real materials.

\section{Summary and outlook}
\label{sec:summary}

In summary, we have investigated the antisymmetric thermoelectric conductivity in an electron system coupled with a polarization mode in a ferroaxial ordered phase.
We have introduced a minimal model of a two-dimensional three-orbital system on a square-octagon lattice with ferroaxial order and coupling between electrons and a bosonic mode and formulated the antisymmetric thermoelectric effect based on the Boltzmann transport theory up to the second order in the electron-mode coupling strength.
We have found that both mode-drag and electron-scattering processes contribute to the antisymmetric thermoelectric effect.
Applying this framework to the three-orbital model, we have shown that the antisymmetric thermoelectric conductivity can be nonzero owing to the ferroaxial order.
We have clarified that skew scattering between electrons and the polarization mode makes an important contribution to the antisymmetric thermoelectric conductivity at low temperatures when a single band crosses the Fermi level.
We have also elucidated the characteristic dependence of the antisymmetric thermoelectric conductivity on the polarization-mode dispersion.
We have found that the ratio of the magnitudes of the mode-drag and electron-scattering contributions is approximately proportional to the square of the mode bandwidth, and both contributions are enhanced for a small polarization-mode gap.
These results provide a microscopic understanding of the antisymmetric thermoelectric effect in ferroaxial metals and may be useful for observing the antisymmetric thermoelectric effect in real materials and for the design of materials with a large antisymmetric thermoelectric response.

In the present calculations, we evaluate $\delta f_{n\vk}$ in Eq.~\eqref{eq:current} up to the second order in the coupling strength $g$.
To extend the calculations including higher-order contributions, we can use the iterative method introduced in Refs.~\cite{Protik2020,ProtikBroido2020,Protik2022} to compute $\delta f_{n\vk}$ and $\delta n_{\vq}$ self-consistently by solving the Boltzmann equations of electrons and a polarization mode in Eqs.~\eqref{eq:be_e2} and \eqref{eq:be_p2} with the collision integrals in Eqs.~\eqref{eq:collision_integral_e} and \eqref{eq:collision_integral_p} and the absorption rate in Eq.~\eqref{eq:deltaF}.
Such iterative calculations enable us to discuss the antisymmetric thermoelectric conductivity beyond second order in $g$.
Furthermore, a formulation using thermal Green's functions, as developed for phonon drag~\cite{Ogata2019,Matsuura2019,Endo2024}, could help clarify how the present mechanism operates beyond the Boltzmann regime.

The model introduced in the present study is a minimal model to discuss the antisymmetric thermoelectric conductivity in a ferroaxial ordered phase.
We can extend the model to more realistic models based on first-principles calculations for specific materials.
In this case, the ferroaxial order parameter $G$ could be determined self-consistently while we regard it as an external parameter in the present study.
We can also take into account realistic polarization modes and electron-mode coupling vertices whereas we have considered two types of polarization modes in the present study.
These extensions are left for future studies to evaluate the antisymmetric thermoelectric conductivity in real materials.

\begin{acknowledgments}
  The authors thank A.~Shitade and M.~Uchida for fruitful discussions.
  This work was supported by Grant-in-Aid for Scientific Research from
  JSPS, KAKENHI Grant Nos.~JP23H01129, JP23H04865, JP24K00563, JP26H00624, and JP26H02230.
  \end{acknowledgments}

\appendix

\section{Heat current generation by an electric field}
\label{app:heat_current}

In this Appendix, we discuss the heat current generation by an electric field as the partner of Onsager relation to the transverse thermoelectric effect~\cite{Onsager1931a,Onsager1931b}.
Here, we consider the case without a temperature gradient $\bm{X}$ and focus on the heat current generation by an electric field $\bm{E}$, and hence, Eq.~\eqref{eq:phi0} is replaced by
\begin{align}
   \phi^{E,(0)}_{e,n\vk}=-\frac{\tau_e\,e\,\bm v_{n\vk}\cdot\bm E}{\kB T},
  \qquad
\phi_{p,\vq}^{E,(0)}=0,
\end{align}
because the polarization mode has no net electric dipole moment and is therefore not directly coupled to a uniform dc electric field.
The heat current density is introduced as
\begin{align}
  \bm{j}^Q=\frac{1}{N_c}\sum_{\vk,n}\xi_{n\vk}\bm v_{n\vk}\delta f_{n\vk}^E+\frac{1}{N_c}\sum_{\vq}\hbar\omega_{\vq}\bm u_{\vq}\delta n_{\vq}^E,
\end{align}
where $\delta f_{n\vk}^E$ and $\delta n_{\vq}^E$ are the deviations of the distribution functions under an electric field $\bm{E}$.
The linear thermoelectric conductivity tensor $\tilde{\alpha}_{ij}$ is defined as
\begin{align}
  j^Q_i=\sum_j\tilde{\alpha}_{ij}E_j=\sum_j\left(\tilde{\alpha}_{ij}^{(0)}+\tilde{\alpha}_{ij}^{(2)}\right)E_j,
\end{align}
in analogy with Eq.~\eqref{eq:alpha}.
We focus on the second-order term $\tilde{\alpha}_{ij}^{(2)}$, which consists of the contributions driven by the second-order deviation of the electron distribution function $\delta f_{n\vk}^{E,(2)}$ and the polarization mode distribution function $\delta n_{\vq}^{E,(2)}$.
The former contribution termed $\tilde{\alpha}_{ij}^{(e)}$ is calculated as
\begin{align}
  &\tilde{\alpha}_{ij}^{(e)}=\notag\\
  &\frac{e\tau_e^2}{\kB T}\sum_{mn}\int_{\vk}\int_{\vq}\Gamma_{mn}(\vk,\vq)R_{mn}(\vk,\vq)\left[\Delta \bm h_{mn}(\vk,\vq)\right]_i\left[\Delta\bm v_{mn}(\vk,\vq)\right]_j,
\end{align}
and the latter contribution termed $\tilde{\alpha}_{ij}^{(p)}$ is calculated as
\begin{align}
  &\tilde{\alpha}_{ij}^{(p)}=\notag\\
  &-\frac{e\hbar \tau_e\tau_p}{\kB T}\sum_{mn}\int_{\vk}\int_{\vq}\Gamma_{mn}(\vk,\vq)R_{mn}(\vk,\vq)\omega_{\vq}u_{\vq,i}\left[\Delta \bm v_{mn}(\vk,\vq)\right]_j.
\end{align}
From Eqs.~\eqref{eq:alpha_drag} and \eqref{eq:alpha_el}, we can confirm that $\tilde{\alpha}_{ij}^{(p)}=T\alpha_{ji}^{\mathrm{drag}}$ and $\tilde{\alpha}_{ij}^{(e)}=T\alpha_{ji}^{\mathrm{el}}$, indicating that the drag part and inelastic scattering part of $\alpha^{(2)}$ correspond to thermal current generation carried by the polarization mode and the electron, respectively, as the Onsager partner of the transverse thermoelectric effect.

\section{Vanishing of the antisymmetric thermoelectric conductivity in the case of momentum-independent electron-mode coupling}
\label{app:vanishing_alpha_A}

In this Appendix, we show that the antisymmetric thermoelectric conductivity $\alpha_A$ vanishes when the electron-mode coupling vertex $\mathcal M_{mn}(\vk,\vq)$ is independent of the momenta $\vk$ and $\vq$.
In this case, the factor $\Gamma_{mn}(\vk,\vq)R_{mn}(\vk,\vq)$ in Eqs.~\eqref{eq:alpha_drag_A} and \eqref{eq:alpha_el_A} are only dependent on the energies of the initial and final states of the electron and the polarization mode, and hence, we can write it as $H(\varepsilon_{n,\vk}, \varepsilon_{m,\vk+\vq},\omega_{\vq})$.
Under this assumption, Eqs.~\eqref{eq:alpha_drag_A} and \eqref{eq:alpha_el_A} are rewritten as
\begin{align}\label{eq:alpha_drag_A2}
  \alpha_A^{\mathrm{drag}}\propto
  \sum_{mn}\int_{\vk}\int_{\vq}H(\varepsilon_{n,\vk}, \varepsilon_{m,\vk+\vq},\omega_{\vq})\,
  \omega_{\vq}\left[\left(\bm{v}_{m,\vk+\vq}-\bm{v}_{n\vk}\right)\times\bm{u}_{\vq}\right]_z
\end{align}
and
\begin{align}\label{eq:alpha_el_A2}
  \alpha_A^{\mathrm{el}}\propto
  \sum_{mn}\int_{\vk}\int_{\vq}H(\varepsilon_{n,\vk}, \varepsilon_{m,\vk+\vq},\omega_{\vq})\,
  \omega_{\vq}\left(\bm{v}_{n\vk}\times \bm{v}_{m,\vk+\vq}\right)_z,
\end{align}
respectively.
Here, we introduce a function $\tilde{H}(\varepsilon,\varepsilon',\omega)$ as the primitive function of $\omega\, H(\varepsilon,\varepsilon',\omega)$ such that $\frac{\partial \tilde{H}(\varepsilon,\varepsilon',\omega)}{\partial\varepsilon'}=\omega H(\varepsilon,\varepsilon',\omega)$ with respect to $\varepsilon'$:
\begin{align}
   \tilde{H}(\varepsilon,\varepsilon',\omega)=\omega\int^{\varepsilon'}H(\varepsilon, x,\omega)dx.
\end{align}
Differentiating this function with respect to $\vq$ leads to
\begin{align}\label{eq:gradHq}
  &\nabla_{\vq}\tilde{H}(\varepsilon_{n,\vk}, \varepsilon_{m,\vk+\vq},\omega_{\vq})
 =\hbar\bm{v}_{m,\vk+\vq}\omega_{\vq} H+\frac{\partial \tilde{H}}{\partial\omega_{\vq}}\bm{u}_{\vq}.
\end{align}
By taking the cross product with $\bm{u}_{\vq}$, the second term on the right-hand side vanishes because $\bm{u}_{\vq}\times\bm{u}_{\vq}=0$, and we have
\begin{align}
  \hbar\omega_{\vq} H\,(\bm{v}_{m,\vk+\vq}\times\bm{u}_{\vq})_z=(\nabla_{\vq}\tilde{H}\times\bm{u}_{\vq})_z = (\nabla_{\vq}\tilde{H}\times\nabla_{\vq}\omega_{\vq})_z.
\end{align}
Using the chain rule for the curl of a product, $\nabla\times(f\bm{A})=\nabla f\times\bm{A}+f\,\nabla\times\bm{A}$ for a scalar $f$ and a vector $\bm{A}$, we can rewrite this as
\begin{align}
  \hbar\omega_{\vq}H\,(\bm{v}_{m,\vk+\vq}\times\bm{u}_{\vq})_z=\bigl[\nabla_{\vq}\times(\tilde{H}\,\nabla_{\vq}\omega_{\vq})\bigr]_z.
\end{align}
Since $\tilde{H}\,\nabla_{\vq}\omega_{\vq}$ is a periodic function of $\vq$, integrating its derivative over the entire Brillouin zone yields zero:
\begin{align}
\int_{\vq}H\,
  \omega_{\vq}\left(\bm{v}_{m,\vk+\vq}\times\bm{u}_{\vq}\right)_z=0
\end{align}

For the second term in the parentheses of Eq.~\eqref{eq:alpha_drag_A2}, we replace the integration variable $\vk$ with $\bm{p}=\vk+\vq$, which gives
\begin{align}\label{eq:alpha_drag_A3}
  &\int_{\vk}\int_{\vq}H(\varepsilon_{n,\vk}, \varepsilon_{m,\vk+\vq},\omega_{\vq})\,
  \omega_{\vq}\left(\bm{v}_{n\vk}\times\bm{u}_{\vq}\right)_z\notag\\
  &\quad=\int_{\bm{p}}\int_{\vq}
  H(\varepsilon_{n,\bm{p}-\vq},\varepsilon_{m,\bm{p}},\omega_{\vq})\,\omega_{\vq}\left(\bm{v}_{n,\bm{p}-\vq}\times\bm{u}_{\vq}\right)_z
\end{align}
In a similar manner to the above, we can show the following relation:
\begin{align}
\int_{\vq}H\,
  \omega_{\vq}\left(\bm{v}_{n,\bm{p}-\vq}\times\bm{u}_{\vq}\right)_z
  =0
\end{align}
Therefore, we show that $\alpha_A^{\mathrm{drag}}=0$ holds when the electron-mode coupling vertex $\mathcal M_{mn}(\vk,\vq)$ is independent of the momenta $\vk$ and $\vq$.

Next, we focus on Eq.~\eqref{eq:alpha_el_A2}.
From Eq.~\eqref{eq:gradHq}, we have
\begin{align}\label{eq:gradHq2}
   H\,\hbar\omega_{\vq}(\bm{v}_{n\vk}\times\bm{v}_{m,\vk+\vq})_z
  =\left(\bm{v}_{n\vk}\times\nabla_{\vq}\tilde{H}\right)_z-\frac{\partial \tilde{H}}{\partial\omega_{\vq}}\left(\bm{v}_{n\vk}\times\bm{u}_{\vq}\right)_z
\end{align}
Integrating the first term on the right-hand side with respect to $\vq$ gives
\begin{align}
  \int_{\vq}\left(\bm{v}_{n\vk}\times\nabla_{\vq}\tilde{H}\right)_z=
  \left[\bm{v}_{n\vk}\times \int_{\vq}\nabla_{\vq}\tilde{H}\right]_z=0.
\end{align}
because of the periodicity of $\tilde{H}$ in the Brillouin zone.
The $\bm{k}$ and $\vq$ integral of the second term on the right-hand side of Eq.\eqref{eq:gradHq2} is the same as the left hand side of Eq.~\eqref{eq:alpha_drag_A3} by replacing $H\omega_{\vq}$ with $\frac{\partial \tilde{H}}{\partial\omega_{\vq}}$, and hence, it also vanishes.
Finally, we show that $\alpha_A^{\mathrm{el}}=0$ also holds when the electron-mode coupling vertex $\mathcal M_{mn}(\vk,\vq)$ is independent of the momenta $\vk$ and $\vq$.

\section{Calculation of antisymmetric thermoelectric conductivity in small momentum transfer limit}
\label{app:integral}

In this Appendix, we calculate the following integral in the small momentum transfer limit:
\begin{align}
 I=\int_{\vk}\int_{\vq}\frac{1}{\omega_{\vq}}
 \delta(\varepsilon_{\vk+\vq}-\varepsilon_{\vk}-\hbar\omega_{\vq})
 n_{\vq} f_{\vk} \left(1-f_{\vk+\vq}\right) \Lambda(\bar{\vk})\,q_{\mathsf{n}}^2q_{\mathsf{t}}^2,
\end{align}
where $\Lambda(\bar{\vk})$ is a function of the center momentum $\bar{\vk}=\vk+\vq/2$ and $\bar{\bm v}$ is the group velocity at $\bar{\vk}$.
We also introduce the unit vectors $\hat{\bm{\mathsf{n}}}=\bar{\bm v}/\bar v$ and $\hat{\bm{\mathsf{t}}}=\hat{\bm z}\times\hat{\bm{\mathsf{n}}}$, and $q_{\mathsf{n}}$ and $q_{\mathsf{t}}$ are the components of $\vq$ along these directions.

First, we change the integration variables from $(\vk,\vq)$ to $(\bar{\vk},\vq)$ as
\begin{align}
  \int_{\vk}\int_{\vq}=\frac{1}{(2\pi)^4}\int d\xi_{\bar{\vk}}\oint_{\mathrm{FS}}  \frac{d\ell }{\hbar\bar v} \int dq_{\mathsf{t}}\int dq_{\mathsf{n}},
\end{align}
where $\xi_{\bar{\vk}}$ is the energy of the electron measured from the Fermi energy, and $\oint_{\mathrm{FS}} d\ell $ is the integral for the component of $\bar{\bm{k}}$ along the Fermi surface.
Next, we perform the integral over $\xi_{\bar{\vk}}$.
From Eq.~\eqref{eq:energy_change}, the energies of the initial and final states of the electron are approximated as $\xi_{\vk}=\xi_{\bar{\vk}}-\hbar\bar v q_{\mathsf{n}}/2$ and $\xi_{\vk+\vq}=\xi_{\bar{\vk}}+\hbar\bar v q_{\mathsf{n}}/2$, respectively.
Moreover, using the energy conservation condition $\xi_{\vk+\vq}-\xi_{\vk}=\hbar\omega_{\vq}$, we have $\hbar\bar v q_{\mathsf{n}}=\hbar\omega_{\vq}$.
Here, we assume that $\xi_{\bar\vk}$ dependence of $\bar v$ and $\Lambda$ are negligible and can be replaced by their values at the Fermi surface.
Then, the integral over $\xi_{\bar{\vk}}$ is calculated as~\cite{Hwang2008}
\begin{align}
&\int d\xi_{\bar{\vk}} f_{\vk} \left(1-f_{\vk+\vq}\right)\notag\\
&=\int d\xi_{\bar{\vk}} \frac{1}{e^{(\xi_{\bar{\vk}}-\hbar\omega_{\vq}/2)/\kB T}+1}\frac{1}{e^{-(\xi_{\bar{\vk}}+\hbar\omega_{\vq}/2)/\kB T}+1}\notag\\
&=\hbar\omega_{\vq}\left(1+n_{\vq}\right).
\end{align}

As the next step, we perform the integral over $q_{\mathsf{n}}$.
Using Eq.~\eqref{eq:energy_change}, the argument of the delta function is given by $\hbar\bar v\,q_{\mathsf{n}}-\hbar\omega_{\vq}$.
Since $\omega_{\vq}^2=\Delta^2+\Omega^2(q_{\mathsf{n}}^2+q_{\mathsf{t}}^2)$, the solution of the equation $\hbar\bar v\,q_{\mathsf{n}}-\hbar\omega_{\vq}=0$ is given by
\begin{align}
 \omega^{*2}\left(1-\frac{\Omega^2}{\bar v^2}\right)=\Delta^2+\Omega^2q_{\mathsf{t}}^2,
\end{align}
where $q_{\mathsf{n}}^*=\omega^*/\bar v$ and $\omega^*=\omega_{\vq^*}$ with $\vq^*=q_{\mathsf{n}}^*\hat{\bm{\mathsf{n}}}+q_{\mathsf{t}}\hat{\bm{\mathsf{t}}}$.
Here, we assume that the condition $\bar v>\Omega$ is satisfied throughout the Fermi surface.
By performing the integral over $q_{\mathsf{n}}$, we have
\begin{align}
   I=\frac{1}{(2\pi)^4\hbar}\oint_{\mathrm{FS}} d\ell \,\frac{\Lambda}{\bar v^2-\Omega^2}
 \int dq_{\mathsf{t}} n_{\vq^*}\bigl[1+n_{\vq^*}\bigr] q_{\mathsf{n}}^{*2}q_{\mathsf{t}}^2.
\end{align}
We carry out the integral over $q_{\mathsf{t}}$ as
\begin{align}
   \int dq_{\mathsf{t}} n_{\vq^*}\bigl[1+n_{\vq^*}\bigr] q_{\mathsf{n}}^{*2}q_{\mathsf{t}}^2
 =\frac{2(\kB T)^5}{\hbar^5\Omega^3\,\bar v^2}\left(1-\frac{\Omega^2}{\bar v^2}\right)^{3/2}\Phi(x_0),
\end{align}
where $x_0=\frac{\hbar\Delta}{\kB T\sqrt{1-\Omega^2/\bar v^2}}$ and $\Phi(x_0)$ is given by
\begin{align}
  \Phi(x_0)=\int_{x_0}^{\infty} x^3\sqrt{x^2-x_0^2}\frac{e^x}{(e^x-1)^2}dx.
\end{align}
Finally, we obtain the expression of the integral $I$ as
\begin{align}
 I=\frac{(\kB T)^5}{8\pi^4\hbar^6\Omega^3}
 \oint_{\mathrm{FS}} d\ell \,\frac{\Lambda}{\bar v^4}\sqrt{1-\frac{\Omega^2}{\bar v^2}}\Phi(x_0).
 \label{eq:I_final}
\end{align}
When $x_0$ is small, namely $\hbar\Delta\ll\kB T\sqrt{1-\Omega^2/\bar v^2}$, we can expand $\Phi(x_0)$ as $\Phi(x_0)=\frac{4\pi^4}{15}-\frac{\pi^2}{6}x_0^2+\frac{1}{16}x_0^4+\mathcal{O}(x_0^6)$.
By considering the zeroth-order term in the expansion, we can approximate the integral $I$ as
\begin{align}
 I\approx\frac{(\kB T)^5}{30\hbar^6\,\Omega^3}
 \oint_{\mathrm{FS}} d\ell \,\frac{\Lambda}{\bar v^4}\sqrt{1-\frac{\Omega^2}{\bar v^2}}.
 \label{eq:Ismall}
\end{align}

\bibliography{./refs}

@article{Kaganov1979,
  author  = {Kaganov, M. I.},
  title   = {On the theory of kinetic phenomena in axially symmetric and low-symmetry crystals},
  journal = {Sov. Phys. JETP},
  volume  = {50},
  number  = {1},
  pages   = {128--131},
  year    = {1979},
  url     = {https://jetp.ras.ru/cgi-bin/dn/e_050_01_0128.pdf}
}

@article{Kurganskii1985,
  title = {Integration over the Two-Dimensional {Brillouin} Zone},
  author = {Kurganskii, S. I. and Dubrovskii, O. I. and Domashevskaya, E. P.},
  journal = {Phys. Status Solidi B},
  volume = {129},
  number = {1},
  pages = {293--299},
  year = {1985},
  doi = {10.1002/pssb.2221290129},
  url = {https://doi.org/10.1002/pssb.2221290129}
}

@article{Smit1955,
  title = {The Spontaneous {Hall} Effect in Ferromagnetics {I}},
  author = {Smit, J.},
  journal = {Physica},
  volume = {21},
  pages = {877--887},
  year = {1955},
  doi = {10.1016/S0031-8914(55)92596-9},
  url = {https://doi.org/10.1016/S0031-8914(55)92596-9}
}

@article{Smit1958,
  title = {The Spontaneous {Hall} Effect in Ferromagnetics {II}},
  author = {Smit, J.},
  journal = {Physica},
  volume = {24},
  pages = {39--51},
  year = {1958},
  doi = {10.1016/S0031-8914(58)93541-9},
  url = {https://doi.org/10.1016/S0031-8914(58)93541-9}
}

@article{Nomura2026,
  title = {Ferroaxial Order of the Monolayer Ice in Martyite},
  author = {Nomura, Toshihiro and Kitou, Shunsuke and Komatsu, Junichi and
            Kimura, Jun and Koga, Kenichiro and Hasegawa, Takumi and
            Ogita, Norio and Nakamura, Yuiga and Ishikawa, Hajime and
            Yajima, Takeshi and Matsuo, Akira and Kofu, Maiko and
            Yamamuro, Osamu and Hiroi, Zenji and Tomita, Yusuke and
            Arima, Taka-hisa and Matsuo, Takasuke},
  journal = {J. Am. Chem. Soc.},
  volume = {148},
  pages = {10554--10560},
  year = {2026},
  doi = {10.1021/jacs.5c19407},
  url = {https://doi.org/10.1021/jacs.5c19407}
}

@article{Shiro2026,
  title = {Spatially Dispersive Second-Harmonic Generation in Ferroaxial Systems},
  author = {Shiro, Takumi and Hayami, Satoru},
  journal = {J. Phys. Soc. Jpn.},
  volume = {95},
  pages = {113701},
  year = {2026},
  doi = {10.7566/JPSJ.95.113701},
  url = {https://doi.org/10.7566/JPSJ.95.113701}
}

@article{DiMatteo2017,
  title = {Nature of the tensor order in {Cd$_2$Re$_2$O$_7$}},
  author = {Di Matteo, S. and Norman, M. R.},
  journal = {Phys. Rev. B},
  volume = {96},
  pages = {115156},
  year = {2017},
  doi = {10.1103/PhysRevB.96.115156},
  url = {https://doi.org/10.1103/PhysRevB.96.115156}
}

@article{Hayami2019,
  title = {Electric Toroidal Quadrupoles in the Spin-Orbit-Coupled Metal {Cd$_2$Re$_2$O$_7$}},
  author = {Hayami, Satoru and Yanagi, Yuki and Kusunose, Hiroaki and Motome, Yukitoshi},
  journal = {Phys. Rev. Lett.},
  volume = {122},
  pages = {147602},
  year = {2019},
  doi = {10.1103/PhysRevLett.122.147602},
  url = {https://doi.org/10.1103/PhysRevLett.122.147602}
}

@article{Cheong2018,
  title = {Broken symmetries, non-reciprocity, and multiferroicity},
  author = {Cheong, Sang-Wook and Talbayev, Diyar and Kiryukhin, Valery and Saxena, Avadh},
  journal = {npj Quantum Mater.},
  volume = {3},
  pages = {19},
  year = {2018},
  doi = {10.1038/s41535-018-0092-5},
  url = {https://doi.org/10.1038/s41535-018-0092-5}
}

@article{Cheong2021,
  title = {Permutable {SOS} (symmetry operational similarity)},
  author = {Cheong, Sang-Wook and Lim, Seongjoon and Du, Kai and Huang, Fei-Ting},
  journal = {npj Quantum Mater.},
  volume = {6},
  pages = {58},
  year = {2021},
  doi = {10.1038/s41535-021-00346-1},
  url = {https://doi.org/10.1038/s41535-021-00346-1}
}

@article{Cheong2019,
  title = {{SOS}: symmetry-operational similarity},
  author = {Cheong, Sang-Wook},
  journal = {npj Quantum Mater.},
  volume = {4},
  pages = {53},
  year = {2019},
  doi = {10.1038/s41535-019-0193-9},
  url = {https://doi.org/10.1038/s41535-019-0193-9}
}

@article{Hayami2018,
  title = {Microscopic Description of Electric and Magnetic Toroidal Multipoles in Hybrid Orbitals},
  author = {Hayami, Satoru and Kusunose, Hiroaki},
  journal = {J. Phys. Soc. Jpn.},
  volume = {87},
  pages = {033709},
  year = {2018},
  doi = {10.7566/JPSJ.87.033709},
  url = {https://doi.org/10.7566/JPSJ.87.033709}
}

@article{Yatsushiro2021,
  title = {Multipole classification in 122 magnetic point groups for unified understanding of multiferroic responses and transport phenomena},
  author = {Yatsushiro, Megumi and Kusunose, Hiroaki and Hayami, Satoru},
  journal = {Phys. Rev. B},
  volume = {104},
  pages = {054412},
  year = {2021},
  doi = {10.1103/PhysRevB.104.054412},
  url = {https://doi.org/10.1103/PhysRevB.104.054412}
}

@article{Dzyaloshinskii1960,
  title = {On the magneto-electrical effect in antiferromagnets},
  author = {Dzyaloshinskii, I. E.},
  journal = {Sov. Phys. JETP},
  volume = {10},
  pages = {628--629},
  year = {1960},
  url = {https://jetp.ras.ru/cgi-bin/dn/e_010_03_0628.pdf}
}

@article{Astrov1960,
  title = {The magnetoelectric effect in antiferromagnetics},
  author = {Astrov, D. N.},
  journal = {Sov. Phys. JETP},
  volume = {11},
  pages = {708--709},
  year = {1960},
  url = {https://jetp.ras.ru/cgi-bin/dn/e_011_03_0708.pdf}
}

@article{Spaldin2008,
  title = {The toroidal moment in condensed-matter physics and its relation to the magnetoelectric effect},
  author = {Spaldin, Nicola A. and Fiebig, Manfred and Mostovoy, Maxim},
  journal = {J. Phys.: Condens. Matter},
  volume = {20},
  pages = {434203},
  year = {2008},
  doi = {10.1088/0953-8984/20/43/434203},
  url = {https://doi.org/10.1088/0953-8984/20/43/434203}
}

@article{Hayami2018Classification,
  title = {Classification of atomic-scale multipoles under crystallographic point groups and application to linear response tensors},
  author = {Hayami, Satoru and Yatsushiro, Megumi and Yanagi, Yuki and Kusunose, Hiroaki},
  journal = {Phys. Rev. B},
  volume = {98},
  pages = {165110},
  year = {2018},
  doi = {10.1103/PhysRevB.98.165110},
  url = {https://doi.org/10.1103/PhysRevB.98.165110}
}

@article{Nasu2022,
  title = {Antisymmetric thermopolarization by electric toroidicity},
  author = {Nasu, Joji and Hayami, Satoru},
  journal = {Phys. Rev. B},
  volume = {105},
  issue = {24},
  pages = {245125},
  numpages = {11},
  year = {2022},
  month = {Jun},
  publisher = {American Physical Society},
  doi = {10.1103/PhysRevB.105.245125},
  url = {https://doi.org/10.1103/PhysRevB.105.245125}
}

@article{Protik2020,
  title = {Electron-phonon drag enhancement of transport properties from a fully coupled ab initio {Boltzmann} formalism},
  author = {Protik, Nakib H. and Kozinsky, Boris},
  journal = {Phys. Rev. B},
  volume = {102},
  issue = {24},
  pages = {245202},
  numpages = {14},
  year = {2020},
  month = {Dec},
  publisher = {American Physical Society},
  doi = {10.1103/PhysRevB.102.245202},
  url = {https://doi.org/10.1103/PhysRevB.102.245202}
}

@article{Hayami2022,
  title = {Electric Ferro-Axial Moment as Nanometric Rotator and Source of Longitudinal Spin Current},
  author = {Hayami, Satoru and Oiwa, Rikuto and Kusunose, Hiroaki},
  journal = {J. Phys. Soc. Jpn.},
  volume = {91},
  issue = {11},
  pages = {113702},
  numpages = {5},
  year = {2022},
  month = {Nov},
  publisher = {The Physical Society of Japan},
  doi = {10.7566/JPSJ.91.113702},
  url = {https://doi.org/10.7566/JPSJ.91.113702}
}

@article{Kirikoshi2023,
  title = {Rotational Response Induced by Electric Toroidal Dipole},
  author = {Kirikoshi, Akimitsu and Hayami, Satoru},
  journal = {J. Phys. Soc. Jpn.},
  volume = {92},
  issue = {12},
  pages = {123703},
  numpages = {5},
  year = {2023},
  month = {Dec},
  publisher = {The Physical Society of Japan},
  doi = {10.7566/JPSJ.92.123703},
  url = {https://doi.org/10.7566/JPSJ.92.123703}
}

@article{Xie2026,
  title = {Spinless electric toroidal multipoles in ferroaxial {${\mathrm{K}}_{2}{\mathrm{Zr}}({\mathrm{PO}}_{4})_{2}$} revealed by symmetry-adapted closest {Wannier} analysis},
  author = {Xie, Yu and Oiwa, Rikuto and Hayami, Satoru},
  journal = {Phys. Rev. B},
  volume = {113},
  issue = {20},
  pages = {205133},
  numpages = {11},
  year = {2026},
  month = {May},
  publisher = {American Physical Society},
  doi = {10.1103/j6tr-ggn9},
  url = {https://doi.org/10.1103/j6tr-ggn9}
}

@article{Onsager1931a,
  title = {Reciprocal Relations in Irreversible Processes. {I}.},
  author = {Onsager, Lars},
  journal = {Phys. Rev.},
  volume = {37},
  issue = {4},
  pages = {405--426},
  numpages = {22},
  year = {1931},
  month = {Feb},
  publisher = {American Physical Society},
  doi = {10.1103/PhysRev.37.405},
  url = {https://doi.org/10.1103/PhysRev.37.405}
}

@article{Onsager1931b,
  title = {Reciprocal Relations in Irreversible Processes. {II}.},
  author = {Onsager, Lars},
  journal = {Phys. Rev.},
  volume = {38},
  issue = {12},
  pages = {2265--2279},
  numpages = {15},
  year = {1931},
  month = {Dec},
  publisher = {American Physical Society},
  doi = {10.1103/PhysRev.38.2265},
  url = {https://doi.org/10.1103/PhysRev.38.2265}
}

@article{Herring1954,
  title = {Theory of the Thermoelectric Power of Semiconductors},
  author = {Herring, Conyers},
  journal = {Phys. Rev.},
  volume = {96},
  issue = {5},
  pages = {1163--1187},
  numpages = {25},
  year = {1954},
  month = {Dec},
  publisher = {American Physical Society},
  doi = {10.1103/PhysRev.96.1163},
  url = {https://doi.org/10.1103/PhysRev.96.1163}
}

@article{Protik2022,
  title = {The elphbolt ab initio solver for the coupled electron-phonon {Boltzmann} transport equations},
  author = {Protik, Nakib H. and Li, Chunhua and Pruneda, Miguel and Broido, David and Ordej{\'o}n, Pablo},
  journal = {npj Comput. Mater.},
  volume = {8},
  pages = {28},
  numpages = {9},
  year = {2022},
  month = {Feb},
  publisher = {Nature Publishing Group},
  doi = {10.1038/s41524-022-00710-0},
  url = {https://doi.org/10.1038/s41524-022-00710-0}
}

@book{Ashcroft1976_13,
  title = {Solid State Physics},
  author = {Ashcroft, Neil W. and Mermin, N. David},
  publisher = {Holt, Rinehart and Winston},
  chapter = {13},
  address = {New York},
  year = {1976}
}

@article{Hlinka2016,
  title = {Symmetry Guide to Ferroaxial Transitions},
  author = {Hlinka, J. and Privratska, J. and Ondrejkovic, P. and Janovec, V.},
  journal = {Phys. Rev. Lett.},
  volume = {116},
  pages = {177602},
  year = {2016},
  doi = {10.1103/PhysRevLett.116.177602},
  url = {https://doi.org/10.1103/PhysRevLett.116.177602}
}

@article{Hayami2022Vortex,
  title = {Ferroaxial moment induced by vortex spin texture},
  author = {Hayami, Satoru},
  journal = {Phys. Rev. B},
  volume = {106},
  pages = {144402},
  year = {2022},
  doi = {10.1103/PhysRevB.106.144402},
  url = {https://doi.org/10.1103/PhysRevB.106.144402}
}

@article{Bhowal2024,
  title = {Electric toroidal dipole order and hidden spin polarization in ferroaxial materials},
  author = {Bhowal, Sayantika and Spaldin, Nicola A.},
  journal = {Phys. Rev. Research},
  volume = {6},
  pages = {043141},
  year = {2024},
  doi = {10.1103/PhysRevResearch.6.043141},
  url = {https://doi.org/10.1103/PhysRevResearch.6.043141}
}

@article{Luo2021,
  title = {Ultrafast Modulations and Detection of a Ferro-Rotational Charge Density Wave Using Time-Resolved Electric Quadrupole Second Harmonic Generation},
  author = {Luo, Xiangpeng and Obeysekera, Dimuthu and Won, Choongjae and Sung, Suk Hyun and Schnitzer, Noah and Hovden, Robert and Cheong, Sang-Wook and Yang, Junjie and Sun, Kai and Zhao, Liuyan},
  journal = {Phys. Rev. Lett.},
  volume = {127},
  pages = {126401},
  year = {2021},
  doi = {10.1103/PhysRevLett.127.126401},
  url = {https://doi.org/10.1103/PhysRevLett.127.126401}
}

@article{Alekseev2024,
  title = {Charge density waves with nontrivial orbital textures in rare earth tritellurides},
  author = {Alekseev, Sergey and Ghorashi, Sayed Ali Akbar and Fernandes, Rafael M. and Cano, Jennifer},
  journal = {Phys. Rev. B},
  volume = {110},
  pages = {205103},
  year = {2024},
  doi = {10.1103/PhysRevB.110.205103},
  url = {https://doi.org/10.1103/PhysRevB.110.205103}
}

@article{Barantani2026,
  title = {Resonant chiral dressing by amplitude fluctuations in a ferroaxial electronic crystal},
  author = {Barantani, Francesco and Peng, Xinyue and Vi{\~n}as Bostr{\"o}m, Emil and Gao, Frank Y. and You, Wenjing and Klein, Patrick and Glier, Tomke and Fava, Sebastian and Kim, Daeheon and Shin, Dongbin and Zhang, Shangjie and Diekmann, Florian K. and Zhou, Jianshi and Berger, Helmuth and Rossnagel, Kai and R{\"u}bhausen, Michael and Benfatto, Lara and Rubio, Angel and Baldini, Edoardo},
  journal = {Nat. Phys.},
  volume = {22},
  pages = {720--727},
  year = {2026},
  doi = {10.1038/s41567-026-03241-3},
  url = {https://doi.org/10.1038/s41567-026-03241-3}
}

@article{Hayami2023,
  title = {Unconventional {Hall} effect and magnetoresistance induced by metallic ferroaxial ordering},
  author = {Hayami, Satoru and Oiwa, Rikuto and Kusunose, Hiroaki},
  journal = {Phys. Rev. B},
  volume = {108},
  pages = {085124},
  year = {2023},
  doi = {10.1103/PhysRevB.108.085124},
  url = {https://doi.org/10.1103/PhysRevB.108.085124}
}

@article{Inda2025,
  title = {Emergent cross-product-type spin-orbit coupling under ferroaxial ordering},
  author = {Inda, Akane and Hayami, Satoru},
  journal = {Phys. Rev. B},
  volume = {111},
  pages = {L041104},
  year = {2025},
  doi = {10.1103/PhysRevB.111.L041104},
  url = {https://doi.org/10.1103/PhysRevB.111.L041104}
}

@article{Jo2026,
  title = {Unconventional orbital currents and torques due to ferro-rotational orbital textures},
  author = {Jo, Daegeun and Oppeneer, Peter M.},
  journal = {npj Spintronics},
  volume = {4},
  pages = {22},
  year = {2026},
  doi = {10.1038/s44306-026-00141-3},
  url = {https://doi.org/10.1038/s44306-026-00141-3}
}

@article{Tsaousidou2001,
  title = {Fundamental relationship between the {Herring} and {Cantrell-Butcher} formulas for the phonon-drag thermopower of two-dimensional electron and hole gases},
  author = {Tsaousidou, M. and Butcher, P. N. and Triberis, G. P.},
  journal = {Phys. Rev. B},
  volume = {64},
  pages = {165304},
  year = {2001},
  doi = {10.1103/PhysRevB.64.165304},
  url = {https://doi.org/10.1103/PhysRevB.64.165304}
}

@article{Watzman2016,
  title = {Magnon-drag thermopower and {Nernst} coefficient in {Fe}, {Co}, and {Ni}},
  author = {Watzman, Sarah J. and Duine, Rembert A. and Tserkovnyak, Yaroslav and Boona, Stephen R. and Jin, Hyungyu and Prakash, Arati and Zheng, Yuanhua and Heremans, Joseph P.},
  journal = {Phys. Rev. B},
  volume = {94},
  pages = {144407},
  year = {2016},
  doi = {10.1103/PhysRevB.94.144407},
  url = {https://doi.org/10.1103/PhysRevB.94.144407}
}

@article{Tang2023,
  title = {Nonlocal drag thermoelectricity generated by ferroelectric {van der Waals} heterostructures},
  author = {Tang, Ping and Uchida, Ken-ichi and Bauer, Gerrit E. W.},
  journal = {Phys. Rev. B},
  volume = {107},
  pages = {L121406},
  year = {2023},
  doi = {10.1103/PhysRevB.107.L121406},
  url = {https://doi.org/10.1103/PhysRevB.107.L121406}
}

@article{Jiang2022,
  title = {Phonon drag thermal {Hall} effect in metallic strontium titanate},
  author = {Jiang, Shan and Li, Xiaokang and Fauqu{\'e}, Beno{\^i}t and Behnia, Kamran},
  journal = {Proc. Natl. Acad. Sci. U.S.A.},
  volume = {119},
  pages = {e2201975119},
  year = {2022},
  doi = {10.1073/pnas.2201975119},
  url = {https://doi.org/10.1073/pnas.2201975119}
}

@article{Endo2024,
  title = {Phonon drag effect in {Nernst} and thermal {Hall} effects: General theory and application to dilute metal {SrTiO$_{3-\delta}$}},
  author = {Endo, Junya and Matsuura, Hiroyasu and Ogata, Masao},
  journal = {Phys. Rev. B},
  volume = {110},
  pages = {205121},
  year = {2024},
  doi = {10.1103/PhysRevB.110.205121},
  url = {https://doi.org/10.1103/PhysRevB.110.205121}
}

@article{Jin2020,
  title = {Observation of a ferro-rotational order coupled with second-order nonlinear optical fields},
  author = {Jin, Wencan and Drueke, Elizabeth and Li, Siwen and Admasu, Alemayehu and Owen, Rachel and Day, Matthew and Sun, Kai and Cheong, Sang-Wook and Zhao, Liuyan},
  journal = {Nat. Phys.},
  volume = {16},
  pages = {42--46},
  year = {2020},
  doi = {10.1038/s41567-019-0695-1},
  url = {https://doi.org/10.1038/s41567-019-0695-1}
}

@article{Yamagishi2023,
  title = {Ferroaxial Transitions in Glaserite-type Compounds: Database Screening, Phonon Calculations, and Experimental Verification},
  author = {Yamagishi, Shigetada and Hayashida, Takeshi and Misawa, Ryusuke and Kimura, Kenta and Hagihala, Masato and Murata, Tomoki and Hirose, Sakyo and Kimura, Tsuyoshi},
  journal = {Chem. Mater.},
  volume = {35},
  pages = {747--754},
  year = {2023},
  doi = {10.1021/acs.chemmater.2c03540},
  url = {https://doi.org/10.1021/acs.chemmater.2c03540}
}

@article{DayRoberts2025,
  title = {Piezoresistivity as a Fingerprint of Ferroaxial Transitions},
  author = {Day-Roberts, Ezra and Fernandes, Rafael M. and Birol, Turan},
  journal = {Phys. Rev. Lett.},
  volume = {134},
  pages = {016401},
  year = {2025},
  doi = {10.1103/PhysRevLett.134.016401},
  url = {https://doi.org/10.1103/PhysRevLett.134.016401}
}

@article{Hayashida2020,
  title = {Visualization of ferroaxial domains in an order-disorder type ferroaxial crystal},
  author = {Hayashida, T. and Uemura, Y. and Kimura, K. and Matsuoka, S. and Morikawa, D. and Hirose, S. and Tsuda, K. and Hasegawa, T. and Kimura, T.},
  journal = {Nat. Commun.},
  volume = {11},
  pages = {4582},
  year = {2020},
  doi = {10.1038/s41467-020-18408-6},
  url = {https://doi.org/10.1038/s41467-020-18408-6}
}

@article{Kusuno2026,
  title = {Raman Optical Activity Induced by Ferroaxial Order in {NiTiO$_3$}},
  author = {Kusuno, Gakuto and Hayashida, Takeshi and Nagai, Takayuki and Watanabe, Hikaru and Oiwa, Rikuto and Kimura, Tsuyoshi and Satoh, Takuya},
  journal = {Phys. Rev. Lett.},
  volume = {136},
  pages = {206902},
  year = {2026},
  doi = {10.1103/wrv8-4f7k},
  url = {https://doi.org/10.1103/wrv8-4f7k}
}

@article{Zeng2025,
  title = {Photo-induced nonvolatile rewritable ferroaxial switching},
  author = {Zeng, Z. and F{\"o}rst, M. and Fechner, M. and Prabhakaran, D. and Radaelli, P. G. and Cavalleri, A.},
  journal = {Science},
  volume = {390},
  pages = {195--198},
  year = {2025},
  doi = {10.1126/science.adz5230},
  url = {https://doi.org/10.1126/science.adz5230}
}

@article{Liu2023,
  title = {Electrical switching of ferro-rotational order in nanometre-thick {1T-TaS$_2$} crystals},
  author = {Liu, Gan and Qiu, Tianyu and He, Kuanyu and Liu, Yizhou and Lin, Dongjing and Ma, Zhen and Huang, Zhentao and Tang, Wenna and Xu, Jie and Watanabe, Kenji and Taniguchi, Takashi and Gao, Libo and Wen, Jinsheng and Liu, Jun-Ming and Yan, Binghai and Xi, Xiaoxiang},
  journal = {Nat. Nanotechnol.},
  volume = {18},
  pages = {854--860},
  year = {2023},
  doi = {10.1038/s41565-023-01403-5},
  url = {https://doi.org/10.1038/s41565-023-01403-5}
}

@article{Yang2025,
  title = {Signature of magnetoelectric coupling driven finite momentum pairing in {3D} {Ising} superconductor},
  author = {Yang, F. Z. and Zhang, H. D. and Mandal, Saswata and Meng, F. Y. and Fabbris, G. and Said, A. H. and Mercado Lozano, P. and Rajapitamahuni, A. and Vescovo, E. and Nelson, C. and Lin, S. and Park, Y. and Clements, E. M. and Ward, T. Z. and Lee, H.-N. and Lei, H. C. and Liu, C. X. and Miao, H.},
  journal = {Nat. Commun.},
  volume = {16},
  pages = {6626},
  year = {2025},
  doi = {10.1038/s41467-025-61882-z},
  url = {https://doi.org/10.1038/s41467-025-61882-z}
}

@article{Giustino2017,
  title = {Electron-phonon interactions from first principles},
  author = {Giustino, Feliciano},
  journal = {Rev. Mod. Phys.},
  volume = {89},
  issue = {1},
  pages = {015003},
  numpages = {63},
  year = {2017},
  month = {Feb},
  publisher = {American Physical Society},
  doi = {10.1103/RevModPhys.89.015003},
  url = {https://doi.org/10.1103/RevModPhys.89.015003}
}

@article{Slater1954,
  title = {Simplified {LCAO} Method for the Periodic Potential Problem},
  author = {Slater, J. C. and Koster, G. F.},
  journal = {Phys. Rev.},
  volume = {94},
  issue = {6},
  pages = {1498--1524},
  numpages = {27},
  year = {1954},
  month = {Jun},
  publisher = {American Physical Society},
  doi = {10.1103/PhysRev.94.1498},
  url = {https://doi.org/10.1103/PhysRev.94.1498}
}

@article{Sinitsyn2006,
  title = {Coordinate shift in the semiclassical {Boltzmann} equation and the anomalous {Hall} effect},
  author = {Sinitsyn, N. A. and Niu, Q. and MacDonald, A. H.},
  journal = {Phys. Rev. B},
  volume = {73},
  issue = {7},
  pages = {075318},
  numpages = {6},
  year = {2006},
  month = {Feb},
  publisher = {American Physical Society},
  doi = {10.1103/PhysRevB.73.075318},
  url = {https://doi.org/10.1103/PhysRevB.73.075318}
}

@article{Schattner2016,
  title = {Transverse thermoelectric response as a probe for existence of quasiparticles},
  author = {Schattner, Yoni and Oganesyan, Vadim and Orgad, Dror},
  journal = {Phys. Rev. B},
  volume = {94},
  issue = {23},
  pages = {235130},
  numpages = {13},
  year = {2016},
  month = {Dec},
  publisher = {American Physical Society},
  doi = {10.1103/PhysRevB.94.235130},
  url = {https://doi.org/10.1103/PhysRevB.94.235130}
}

@article{Cantrell1987,
  title = {A calculation of the phonon-drag contribution to the thermopower of quasi-{2D} electrons coupled to {3D} phonons. {I}. {General} theory},
  author = {Cantrell, D. G. and Butcher, P. N.},
  journal = {J. Phys. C: Solid State Phys.},
  volume = {20},
  issue = {13},
  pages = {1985--1992},
  numpages = {8},
  year = {1987},
  month = {May},
  publisher = {IOP Publishing},
  doi = {10.1088/0022-3719/20/13/014},
  url = {https://doi.org/10.1088/0022-3719/20/13/014}
}

@article{Hwang2008,
  title = {Acoustic phonon scattering limited carrier mobility in two-dimensional extrinsic graphene},
  author = {Hwang, E. H. and Das Sarma, S.},
  journal = {Phys. Rev. B},
  volume = {77},
  issue = {11},
  pages = {115449},
  numpages = {6},
  year = {2008},
  month = {Mar},
  publisher = {American Physical Society},
  doi = {10.1103/PhysRevB.77.115449},
  url = {https://doi.org/10.1103/PhysRevB.77.115449}
}

@article{ProtikBroido2020,
  title = {Coupled transport of phonons and carriers in semiconductors: A case study of $n$-doped {GaAs}},
  author = {Protik, Nakib H. and Broido, David A.},
  journal = {Phys. Rev. B},
  volume = {101},
  issue = {7},
  pages = {075202},
  year = {2020},
  month = {Feb},
  publisher = {American Physical Society},
  doi = {10.1103/PhysRevB.101.075202},
  url = {https://doi.org/10.1103/PhysRevB.101.075202}
}

@article{Hosur2013,
  title = {Kerr effect as evidence of gyrotropic order in the cuprates},
  author = {Hosur, Pavan and Kapitulnik, A. and Kivelson, S. A. and Orenstein, J. and Raghu, S.},
  journal = {Phys. Rev. B},
  volume = {87},
  issue = {11},
  pages = {115116},
  numpages = {8},
  year = {2013},
  month = {Mar},
  publisher = {American Physical Society},
  doi = {10.1103/PhysRevB.87.115116},
  url = {https://doi.org/10.1103/PhysRevB.87.115116}
}

@article{Fiorentini2016,
  title = {Thermoelectric coefficients of $n$-doped silicon from first principles via the solution of the {Boltzmann} transport equation},
  author = {Fiorentini, Mattia and Bonini, Nicola},
  journal = {Phys. Rev. B},
  volume = {94},
  issue = {8},
  pages = {085204},
  numpages = {11},
  year = {2016},
  month = {Aug},
  publisher = {American Physical Society},
  doi = {10.1103/PhysRevB.94.085204},
  url = {https://doi.org/10.1103/PhysRevB.94.085204}
}

@article{Macheda2018,
  title = {Magnetotransport phenomena in $p$-doped diamond from first principles},
  author = {Macheda, Francesco and Bonini, Nicola},
  journal = {Phys. Rev. B},
  volume = {98},
  issue = {20},
  pages = {201201},
  numpages = {5},
  year = {2018},
  month = {Nov},
  publisher = {American Physical Society},
  doi = {10.1103/PhysRevB.98.201201},
  url = {https://doi.org/10.1103/PhysRevB.98.201201}
}

@article{Xiao2006,
  title = {{Berry}-Phase Effect in Anomalous Thermoelectric Transport},
  author = {Xiao, Di and Yao, Yugui and Fang, Zhong and Niu, Qian},
  journal = {Phys. Rev. Lett.},
  volume = {97},
  pages = {026603},
  year = {2006},
  doi = {10.1103/PhysRevLett.97.026603},
  url = {https://doi.org/10.1103/PhysRevLett.97.026603}
}

@article{Sakai2018,
  title = {Giant anomalous {Nernst} effect and quantum-critical scaling in a ferromagnetic semimetal},
  author = {Sakai, Akito and Mizuta, Yo Pierre and Nugroho, Agustinus Agung and Sihombing, Rombang and Koretsune, Takashi and Suzuki, Michi-To and Takemori, Nayuta and Ishii, Rieko and Nishio-Hamane, Daisuke and Arita, Ryotaro and Goswami, Pallab and Nakatsuji, Satoru},
  journal = {Nat. Phys.},
  volume = {14},
  pages = {1119--1124},
  year = {2018},
  doi = {10.1038/s41567-018-0225-6},
  url = {https://doi.org/10.1038/s41567-018-0225-6}
}

@article{Tomczak2018,
  title = {Thermoelectricity in correlated narrow-gap semiconductors},
  author = {Tomczak, Jan M.},
  journal = {J. Phys.: Condens. Matter},
  volume = {30},
  pages = {183001},
  year = {2018},
  doi = {10.1088/1361-648X/aab284},
  url = {https://doi.org/10.1088/1361-648X/aab284}
}

@article{Miyasato2007,
  title = {Crossover Behavior of the Anomalous {Hall} Effect and Anomalous {Nernst} Effect in Itinerant Ferromagnets},
  author = {Miyasato, T. and Abe, N. and Fujii, T. and Asamitsu, A. and Onoda, S. and Onose, Y. and Nagaosa, N. and Tokura, Y.},
  journal = {Phys. Rev. Lett.},
  volume = {99},
  pages = {086602},
  year = {2007},
  doi = {10.1103/PhysRevLett.99.086602},
  url = {https://doi.org/10.1103/PhysRevLett.99.086602}
}

@article{Ikhlas2017,
  title = {Large anomalous {Nernst} effect at room temperature in a chiral antiferromagnet},
  author = {Ikhlas, Muhammad and Tomita, Takahiro and Koretsune, Takashi and Suzuki, Michi-To and Nishio-Hamane, Daisuke and Arita, Ryotaro and Otani, Yoshichika and Nakatsuji, Satoru},
  journal = {Nat. Phys.},
  volume = {13},
  pages = {1085--1090},
  year = {2017},
  doi = {10.1038/nphys4181},
  url = {https://doi.org/10.1038/nphys4181}
}

@article{Li2017,
  title = {Anomalous {Nernst} and {Righi-Leduc} Effects in {Mn$_3$Sn}: {Berry} Curvature and Entropy Flow},
  author = {Li, Xiaokang and Xu, Liangcai and Ding, Linchao and Wang, Jinhua and Shen, Mingsong and Lu, Xiufang and Zhu, Zengwei and Behnia, Kamran},
  journal = {Phys. Rev. Lett.},
  volume = {119},
  pages = {056601},
  year = {2017},
  doi = {10.1103/PhysRevLett.119.056601},
  url = {https://doi.org/10.1103/PhysRevLett.119.056601}
}

@article{Jonson1980,
  title = {{Mott}'s formula for the thermopower and the {Wiedemann-Franz} law},
  author = {Jonson, M. and Mahan, G. D.},
  journal = {Phys. Rev. B},
  volume = {21},
  pages = {4223--4229},
  year = {1980},
  doi = {10.1103/PhysRevB.21.4223},
  url = {https://doi.org/10.1103/PhysRevB.21.4223}
}

@article{Jonson1990,
  title = {Electron-phonon contribution to the thermopower of metals},
  author = {Jonson, M. and Mahan, G. D.},
  journal = {Phys. Rev. B},
  volume = {42},
  pages = {9350--9356},
  year = {1990},
  doi = {10.1103/PhysRevB.42.9350},
  url = {https://doi.org/10.1103/PhysRevB.42.9350}
}

@article{Mott1936,
  title = {The resistance and thermoelectric properties of the transition metals},
  author = {Mott, N. F.},
  journal = {Proc. R. Soc. Lond. A},
  volume = {156},
  pages = {368--382},
  year = {1936},
  doi = {10.1098/rspa.1936.0154},
  url = {https://doi.org/10.1098/rspa.1936.0154}
}

@article{Matsuura2019,
  title = {Effect of Phonon Drag on {Seebeck} Coefficient Based on Linear Response Theory: Application to {FeSb$_2$}},
  author = {Matsuura, Hiroyasu and Maebashi, Hideaki and Ogata, Masao and Fukuyama, Hidetoshi},
  journal = {J. Phys. Soc. Jpn.},
  volume = {88},
  pages = {074601},
  year = {2019},
  doi = {10.7566/JPSJ.88.074601},
  url = {https://doi.org/10.7566/JPSJ.88.074601}
}

@article{Ogata2019,
  title = {Range of Validity of {Sommerfeld--Bethe} Relation Associated with {Seebeck} Coefficient and Phonon Drag Contribution},
  author = {Ogata, Masao and Fukuyama, Hidetoshi},
  journal = {J. Phys. Soc. Jpn.},
  volume = {88},
  pages = {074703},
  year = {2019},
  doi = {10.7566/JPSJ.88.074703},
  url = {https://doi.org/10.7566/JPSJ.88.074703}
}

@book{SommerfeldBethe1933,
  title = {Elektronentheorie der {Metalle}},
  author = {Sommerfeld, A. and Bethe, H.},
  series = {Handbuch der {Physik}},
  volume = {24/2},
  publisher = {Springer},
  address = {Berlin},
  year = {1933}
}

@book{MottJones1936,
  title = {The Theory of the Properties of Metals and Alloys},
  author = {Mott, N. F. and Jones, H.},
  publisher = {Oxford University Press},
  address = {Oxford},
  year = {1936}
}

@article{Konye2025,
  title = {Effects of {Berry} curvature and orbital magnetic moment on the magnetothermoelectric transport of {Bloch} electron systems},
  author = {K{\"o}nye, Viktor and Ogata, Masao},
  journal = {Phys. Rev. B},
  volume = {112},
  pages = {125409},
  numpages = {17},
  year = {2025},
  doi = {10.1103/xg2y-yrqv},
  url = {https://doi.org/10.1103/xg2y-yrqv}
}

@unpublished{Edwards2026_arxiv,
  title = {Ferroaxial and nematic transitions in the charge density wave phase of {1T-TiSe$_2$}},
  author = {Edwards, Sarah and Rosenberg, Elliott and Maccari, Ilaria and Wen, Jiaqin and Hu, Chaowei and Xu, Xiaodong and Kim, Jong-Woo and Ryan, Philip J. and Fernandes, Rafael M. and de Juan, Fernando and Gastiasoro, Maria N. and Chu, Jiun-Haw},
  year = {2026},
  eprint = {2603.14614},
  archivePrefix = {arXiv}
}

@unpublished{Jiang2026_arxiv,
  title = {Evidence for ferroaxial order in {1T-TiSe$_2$} via elastoresistivity measurements},
  author = {Jiang, Qianni and Day-Roberts, Ezra and Gonzalez, Benito and Das, Awadhesh and Torchinsky, Darius H. and Birol, Turan and Fernandes, Rafael M. and Fisher, Ian R.},
  year = {2026},
  eprint = {2603.14613},
  archivePrefix = {arXiv}
}

@unpublished{Yamanaka2026_arxiv,
  title = {Thermodynamic Electric Toroidal Dipole and Intrinsic Longitudinal Spin Transport},
  author = {Yamanaka, Taisei and Sato, Takumi and Hayami, Satoru},
  year = {2026},
  eprint = {2609.02443},
  archivePrefix = {arXiv}
}

@unpublished{He2026_arxiv,
  title = {Universal unconventional responses controlled by ferroaxial order},
  author = {He, Zhiren and Khalsa, Guru and Slawi{\'n}ska, Jagoda},
  year = {2026},
  eprint = {2608.30706},
  archivePrefix = {arXiv}
}

@unpublished{Nam2026_arxiv,
  title = {Antisymmetric thermopower without magnetism in three-phase composites},
  author = {Nam, Joohan},
  year = {2026},
  eprint = {2610.36742},
  archivePrefix = {arXiv}
}

@unpublished{Itoh2026_arxiv,
  title = {Observation of nonlocal ferron-drag thermoelectricity},
  author = {Itoh, Takuma and Hirai, Takamasa and Tang, Ping and Sepehri-Amin, Hossein and Iguchi, Ryo and Kozuka, Yusuke and Shimizu, Takao and Akita, Soshi and Mori, Shunsuke and Bauer, Gerrit E. W. and Uchida, Ken-ichi},
  year = {2026},
  eprint = {2608.15596},
  archivePrefix = {arXiv}
}

@unpublished{Chatzikyriakou2026_arxiv,
  title = {Intrinsic longitudinal {Hall} effect in ferroaxial metals with high-order rotation axes},
  author = {Chatzikyriakou, Eleni and Tsirkin, Stepan and Pe{\~n}aranda, Fernando and Pozo, Oscar and Souza, Ivo and de Juan, Fernando},
  year = {2026},
  eprint = {2611.32709},
  archivePrefix = {arXiv}
}
\end{document}